\documentclass[
  reprint,
  superscriptaddress,
  amsmath,
  amssymb,
  aps,
  prd,
  nolongbibliography,
  floatfix
]{revtex4-2}

\usepackage{graphicx}% Include figure files

\usepackage{bm}% bold math
\usepackage{braket, comment}
\usepackage{ulem}

\usepackage[
  hidelinks,
  breaklinks=true,
  pdfusetitle
]{hyperref}
\begin{document}

\title{Pole structure of the \(T_{cs0}(2870)\) in a coupled-channel quark model\\ with three-body forces}

\author{Jongheon Baek}
\email{bjh6941@yonsei.ac.kr}
\affiliation{
Department of Physics and Institute of Physics and Applied Physics,
Yonsei University, Seoul 03722, Korea
}

\author{Makoto Oka}
\email{makoto.oka@riken.jp}
\affiliation{
RIKEN Nishina Center for Accelerator-Based Science,
Wako, Saitama 351-0198, Japan
}

\author{Aaron Park}
\email{aaron.park@yonsei.ac.kr}
\affiliation{
Department of Physics and Institute of Physics and Applied Physics,
Yonsei University, Seoul 03722, Korea
}

\author{Su Houng Lee}
\email{suhoung@yonsei.ac.kr}
\affiliation{
Department of Physics and Institute of Physics and Applied Physics,
Yonsei University, Seoul 03722, Korea
}

\date{\today}

\begin{abstract}
The pole structure of the $T_{cs0}$ around $DK$ and $D^*K^*$ thresholds is studied from the viewpoint of short-distance quark dynamics. A near-threshold resonance such as $T_{cs0} (2870)$ is naturally dominated by the $DK$ and $D^*K^*$ molecular states with $(I,J^P)=(0,0^+)$ or $(1, 0^+)$, while it retains some sensitivity to the compact tetraquark $\bar u\bar d c s$ component. We study the coupled-channel system of the compact tetraquark states with two-meson states using three different quark model Hamiltonians.
For the quark-model sector, we compare a conventional two-body Hamiltonian (2BD), a model including instanton-induced interactions (III), and a model with an effective three-body interaction inspired by two-gluon exchange (TGE).
The parameters of each Hamiltonian are fitted independently to a set of ground-state hadron masses.
The interaction between the mesons in the molecular states is given by the pion exchange potential. A monopole form factor with the cutoff $\Lambda\sim 1$ GeV is introduced to suppress the short-range part. We also take into account the width of $K^*$ as an effective complex threshold.
The quark model Hamiltonian also gives the transition between the molecular states and compact tetraquark components.
All three models yield a pole near their respective $D^*K^*$ thresholds, with masses of $2897$--$2929~\mathrm{MeV}$ and widths of approximately $50$--$60~\mathrm{MeV}$.
Their pole residues are dominated by the $D^*K^*$ contribution.
When we gradually turn off the coupling between the molecular and tetraquark components, the poles move continuously towards a bare compact state.
%although its normalization at full coupling is dominated by the $D^*K^*$ channel.
We also find two other poles between the $DK$ threshold and 3.2~GeV, which show a much stronger model dependence.
The two-gluon-exchange model yields lower- and higher-mass poles with widths of about $250~\mathrm{MeV}$, compared with a few tens of MeV in the other two models.
We also find that the finite $K^*$ width makes the near-threshold pole narrower, but broadens the higher pole.
The pattern of the widths of such resonances may provide us with an additional test of short-distance quark dynamics. %beyond the common near-threshold continuum dominance.}
\end{abstract}

\maketitle

%\tableofcontents

\section{Introduction}
\label{sec:introduction}

The observation of the scalar open-flavor structure originally reported as $X_0(2900)$ and now commonly denoted by $T_{cs0}(2870)$ has opened a particularly clean window on manifestly exotic hadrons \cite{LHCb2020ModelIndependent,LHCb2020Amplitude, LHCb2025Tcs0}. 
For a concise comparison of the measurements, we rewrite the reported Breit--Wigner (BW) parameters as $E_{\rm BW}=M_{\rm BW}-i\Gamma_{\rm BW}/2$:
\begin{align*}
E_{\rm BW}^{2020} &= (2866\pm7\pm2)-i(28.5\pm6\pm2)~\mathrm{MeV},
\\
E_{\rm BW}^{2024} &= (2914\pm11\pm15)-i(64\pm11\pm11.5)~\mathrm{MeV},
\\
E_{\rm BW}^{2025} &= (2883\pm11\pm8)-i(43.5^{+11}_{-23.5}\pm8.5)~\mathrm{MeV}.
\end{align*}
The first and second uncertainties are statistical and systematic, respectively \cite{LHCb2020Amplitude,LHCb2024DstarDK,LHCb2025Tcs0}.
The $T_{cs0}$ has four different valence flavors and is manifestly exotic.
We study the $\bar u\bar d c s$ configuration and suppress its charge label.
Its flavor content alone gives little information about the spatial structure.

The state lies near the $D^*K^*$ threshold, with the $DK$ channel already open.
This has motivated interpretations of these states as a compact tetraquark~\cite{KarlinerRosner2020,WangMengXiaoOkaZhu2021}, an $S$-wave $D^*K^*$ molecule~\cite{MolinaOset2020,MolinaOsetErratum2023,LiuXieGeng2020,WangZhu2022,WangChenMengZhu2024}, or an enhancement arising from rescattering~\cite{LiuYanKeLiXie2020}.
These mechanisms can produce similar structures in the observed mass distribution~\cite{BurnsSwanson2021,DongGuoZou2021}.
We therefore study the coupled-channel poles to examine the underlying dynamics.

Mass spectroscopy provides a useful starting point for exploring the internal structure of multiquark states.
Tetraquarks have several color configurations and rearrangement channels~\cite{WangMengXiaoOkaZhu2021,MengWangOka2025}, and coupling to two-hadron states can change their masses and widths~\cite{YangWangWuOkaZhu2022}.
We combine the short-distance information from constituent-quark models with the effects of these open channels.
The resulting resonances are studied through poles of the analytically continued coupled-channel amplitude~\cite{YangWangWuOkaZhu2022,WangLinChenMengZhu2025}.

We denote the bare compact space by $P$ and the two-meson continuum space by $Q$.
The eigenstates obtained in $P$ before coupling to $Q$ are called bare compact states, and the selected states serve as bare compact seeds.
The labels $P$ and $Q$ distinguish the two basis spaces; their mutual overlap is included explicitly in the coupled-channel equation.

In this work, we investigate the scalar-isoscalar $(I,J^P)=(0,0^+)$ $\bar u\bar d c s$ 
system 
within a coupled-channel framework that includes bare compact states, as well as the
 $DK$ and $D^*K^*$ channels.
We consider three distinct models for the short-distance quark Hamiltonians: a conventional model with two-body quark interactions (2BD), a model including instanton-induced interactions (III) \cite{OkaTakeuchi1989,TakeuchiOka1991,OkaTakeuchi1991,Oka1995,ShinozakiOkaTakeuchi2005,ShinozakiOkaTakeuchi2006,IrieOkaYasui2018}, and a model containing an effective three-body interaction obtained by reducing an enlarged valence-plus-hybrid sector (TGE) \cite{Baek2026ThreeBodyForces,Baek2026FlavorDependency}.
The reduction is achieved by considering explicit $qqqg$ configurations,
that generate an effective TGE-inspired three-body interaction.

Our first question is how a pole connected to a bare compact seed can acquire a large two-meson contribution to its residue.
We follow the poles as the compact--continuum coupling increases and calculate their residues.
For this purpose, we introduce an auxiliary parameter $\lambda$, which continuously interpolates between the full coupled-channel calculation at  $\lambda=1$ and the uncoupled calculation at $\lambda=0$. 
The $\lambda=1\to 0$ trajectories show the connection to the bare states, while the residues give the compact and two-meson contributions at the poles~\cite{SekiharaHyodoJido2015}.
%We compare the results for three Hamiltonians fitted to ordinary-hadron masses.
%Related compact--continuum dynamics have been studied in Ref.~\cite{WangYangWuOkaZhu2024}.}

We study two properties of each pole. 
First, its connection to the compact sector is characterized by the trajectory: we call a pole ``connected to a bare compact seed'' if its trajectory approaches that seed as $\lambda\to0$.
Second, its composition is characterized by the pole residue~\cite{Weinberg1965,SekiharaHyodoJido2015}.
Following Ref.~\cite{SekiharaHyodoJido2015}, we call a pole molecular dominant in a two-meson channel when the corresponding compositeness has a real part close to unity and a small imaginary part, and the other contributions are small.
The complex residue terms depend on the choice of the basis states and are not probabilities in general~\cite{SekiharaHyodoJido2015,SekiharaArai2016}.

The finite width of the $K^*$ also matters near the $D^*K^*$ threshold.
It is large compared with the observed mass separation between  $T_{cs0}$ and the $D^*K^*$ threshold.
We include this width in the continuum propagator and examine its effect on the dispersive and absorptive parts of the pole self-energy~\cite{BaruEtAl2022}.
The $D^*$ is treated as stable because its width is much smaller than that of the $K^*$~\cite{ParticleDataGroup2024}.

Our second question concerns the effect of short-distance three-quark interactions on the dressed pole spectrum.
Among the three models we consider, the second (III) and third (TGE) ones include three-body quark interactions.
When the ordinary-hadron spectrum is refitted, the three-body interaction changes the bare masses, internal mixing, and compact--continuum transition vertices.
The effects can appear in the widths of individual poles as well as their masses.
For both models, we therefore include the respective poles appearing $DK$ threshold up to 3.2 GeV

For threshold states, we use a minimal model space consisting of the lowest bare compact $S$-wave states and the relative-$S$-wave $DK$ and $D^*K^*$ channels.
The interaction in the two-meson continuum space is the long-range Yukawa part of one-pion exchange (OPE), with the contact  term removed.

Using the same long-range continuum interaction in 2BD, III, and TGE allows us to compare the effects of their bare compact Hamiltonians and the resulting compact--continuum couplings.
We then determine the resonance poles and examine their compact and continuum contents through the pole-residue decomposition.

This paper is organized as follows.  In Sec.~\ref{sec:compact_model}, we introduce the three short-distance quark Hamiltonians and the resulting bare compact states.
Section~\ref{sec:coupled_channel} presents the coupled-channel pole equation and the treatment of the unstable $D^*K^*$ channel.  
The pole trajectories, residue decompositions, model dependence, and associated discussion are presented in Sec.~\ref{sec:results}.
Section~\ref{sec:summary} summarizes our conclusions and discusses comparisons with previous $T_{cs0}$ calculations.

\section{Bare compact space}
\label{sec:compact_model}

We first construct the compact $\bar u\bar d c s$ eigenstates that serve as bare inputs to the coupled-channel calculation.
We use three models, 2BD, III and TGE, of the quark model Hamiltonian.
The parameters of each Hamiltonian are fixed independently by the same set of ordinary meson and baryon masses, and the corresponding meson masses and wave functions are subsequently used in the continuum thresholds and compact--continuum transition vertices.
This procedure propagates the model dependence of the short-distance dynamics consistently into the pole calculation with the short-distance inputs fixed by ordinary-hadron data.

\subsection{Hamiltonians in the bare compact space ($P$)}
\label{subsec:compact_hamiltonians}

For $X\in\{\mathrm{2BD},\mathrm{III},\mathrm{TGE}\}$, the intrinsic constituent-quark Hamiltonian is written as
\begin{equation}
H_X=\sum_{i=1}^{N}m_i+\sum_{i=1}^{N}\frac{\mathbf p_i^2}{2m_i}-T_{\rm CM}+\sum_{i<j}V_{ij}^{C}+V_X^{\rm SD},
\label{eq:compact_hamiltonian_general}
\end{equation}
where $N=2$ for mesons, $N=3$ for baryons, and $N=4$ for the bare compact space, and $T_{\rm CM}$ is the center-of-mass kinetic energy.
The common central color- and color-spin interactions are
\begin{align}
V_{ij}^{C}&=-\frac{3}{4}\,F_i^c F_j^c\left(-\frac{\kappa}{r_{ij}}+\sigma r_{ij}-D\right),
\label{eq:central_potential}
\\
V_{ij}^{CS}&=-\frac{3}{4}\, F_i^c F_j^c\frac{\mu_{ij}^{2}}{m_i m_j}\frac{\hbar c}{r_{ij}}e^{-(\mu_{ij}r_{ij}/\hbar c)^2}
\boldsymbol\sigma_i\!\cdot\!\boldsymbol\sigma_j,
\label{eq:colorspin_potential}
\end{align}
with $\mu_{ij}=\alpha+\beta\;{m_i m_j}/({m_i+m_j})$.
Here $F_i^c=\lambda_i^c/2$ for a quark and $F_i^c=-(\lambda_i^{c})^T/2$ for an antiquark.
In 2BD, the short-distance spin-dependent interaction is simply 
\begin{equation}
    V_{\rm 2BD}^{\rm SD}=\sum_{i<j}V_{ij}^{CS}. \label{eq:H_2BD}
\end{equation}

In III, however, because the operator structure of the instanton-induced two-body term is similar to that of $V^{CS}$, the light-quark color-spin interaction is partly replaced by instanton-induced two- and three-body terms,
\begin{equation}
V_{\rm III}^{\rm SD}=\sum_{i<j}\left[(1-p_{ij})V_{ij}^{CS}+p_{ij}V_{{\rm III},ij}^{(2)}\right]+\sum_{i<j<k}p_{ijk}V_{{\rm III},ijk}^{(3)}.
\label{eq:H_III}
\end{equation}
The factors $p_{ij}$ and $p_{ijk}$ select the light-flavor pairs and triplets on which the instanton-induced interaction acts, with antiquark legs treated by charge conjugation.
For the orbital $S$-wave sector considered here, the two- and three-body terms are
\begin{widetext}
\begin{align}
V_{{\rm III},ij}^{(2)}&=\frac{U_0^{(2)}}{m_i m_j}\left[1+\frac{3}{32}s(i) s(j)\,\lambda_i^c\lambda_j^c+\frac{9}{32}\left(\lambda_i^c\lambda_j^c\right)\left(\boldsymbol\sigma_i\!\cdot\!\boldsymbol\sigma_j\right)\right]\delta_{\rho}^{(3)}(\mathbf r_{ij}),
\label{eq:III_two_body} \\
V_{{\rm III},ijk}^{(3)}&=V_0 \Big[1
    - \frac{9}{320}s(i)s(j)s(k)\, d^{abc}\,\lambda_i^a\lambda_j^b\lambda_k^c + \frac{27}{320}\, d^{abc}\,\lambda_i^a\lambda_j^b\lambda_k^c
    \Bigl(
      s(k)\,\boldsymbol{\sigma}_i\cdot\boldsymbol{\sigma}_j
      + s(i)\,\boldsymbol{\sigma}_j\cdot\boldsymbol{\sigma}_k
      + s(j)\,\boldsymbol{\sigma}_k\cdot\boldsymbol{\sigma}_i
    \Bigr)\\
  &\;\;\;\;
    + \frac{3}{32}\sum_{\text{cyc}(i,j,k)}
      \lambda_i^c\lambda_j^c+ \frac{9}{32}\sum_{\text{cyc}(i,j,k)} \lambda_i^c\lambda_j^c\,\boldsymbol{\sigma}_i\cdot\boldsymbol{\sigma}_j
    - \frac{9}{64}\, f^{abc}\,\lambda_i^a\lambda_j^b\lambda_k^c\,
      (\boldsymbol{\sigma}_i\times\boldsymbol{\sigma}_j)\cdot\boldsymbol{\sigma}_k\Big] \times \frac{1}{3}\sum_{{\rm cyc}(i,j,k)}{\delta_{\rho}^{(3)}(\mathbf r_{ij})\delta_{\rho}^{(3)}(\mathbf r_{jk})}. \nonumber
\end{align}
\end{widetext}
where $s(i)=+1$ for a quark and $s(i)=-1$ for an antiquark, and $\delta_{\rho}^{(3)}$ denotes the normalized Gaussian smearing of the contact interaction.
The color-spin operator in $V_{\rm III}^{(3)}$ contains the standard two- and three-body structures generated by the instanton vertex, including the symmetric $d^{abc}$ and antisymmetric $f^{abc}$ color tensors \cite{OkaTakeuchi1989,TakeuchiOka1991,OkaTakeuchi1991,ShinozakiOkaTakeuchi2005,ShinozakiOkaTakeuchi2006}.
The sum denoted by cyc$(i,j,k)$ indicates a sum over the cyclic rotation of $(i,j,k)$.
The strengths $U_0^{(2)}$ and $V_0$ are related through the light-quark condensate; their values are specified in Sec.~\ref{subsec:hadron_fit}.

In TGE, the pairwise color-spin term is supplemented by a genuine three-quark interaction,
\begin{align}
V_{\rm TGE}^{\rm SD}&=\sum_{i<j}V_{ij}^{CS}+V_{\rm TGE}^{(3)},
\label{eq:H_TGE}
\\
V_{\rm TGE}^{(3)}&=\sum_{i<j<k}\left[A\mathcal L_{ijk}^{C-C}+B\mathcal L_{ijk}^{S-S}+C\mathcal L_{ijk}^{C-S}\right] \nonumber\\ &\;\;\;\times \exp[-(m_{ij} r_{ij}+m_{jk}r_{jk}+m_{ki}r_{ki})/\hbar c].
\label{eq:TGE_three_body}
\end{align}
The operators $\mathcal L^{C-C}$, $\mathcal L^{S-S}$, and $\mathcal L^{C-S}$ contain the color, spin, and mixed color-spin structures generated by the irreducible TGE diagrams~\cite{NohEtAl2025}, and $m_{ij}$ denotes the reduced mass associated with the corresponding Jacobi coordinate. Their explicit forms are \cite{Baek2026ThreeBodyForces}
\begin{widetext}
\begin{align}
&\mathcal L^{C-C}_{123}
=\frac{4}{3}\sum_{\text{cyc}(l,i,j)} \frac{\lambda_i^c\lambda_j^c}{M_l}
+
2\,d^{abc}\,\lambda_1^a\lambda_2^b\lambda_3^c\,
\sum_{l=1}^3 \frac{s(l)}{M_l},\label{eq:l12}\\
&\mathcal L^{S-S}_{123}
=
\sum_{\text{cyc}(l,i,j)} \frac{4\,\boldsymbol{\sigma}_i\cdot\boldsymbol{\sigma}_j\,\lambda_i^c\lambda_j^c}{3\,m_l M_l(m_1 m_2 m_3)}
+
\frac{2\,d^{abc}\,\lambda_1^a\lambda_2^b\lambda_3^c}{m_1 m_2 m_3}
\sum_{\text{cyc}(l,i,j)} \frac{s(l)}{m_l M_l}\,
\boldsymbol{\sigma}_i\cdot\boldsymbol{\sigma}_j-
\frac{2\,f^{abc}\,\lambda_1^a\lambda_2^b\lambda_3^c\,
\boldsymbol{\sigma}_1\cdot(\boldsymbol{\sigma}_2\times \boldsymbol{\sigma}_3)}{m_1 m_2 m_3}
\sum_{l=1}^3 \frac{1}{m_l M_l},
\nonumber\\&
\mathcal L^{C-S}_{123}
=\frac{4}{3}\sum_{\text{cyc}(l,i,j)}
\frac{\lambda_i^c\lambda_j^c}{M_l}
\left(\frac{\boldsymbol{\sigma}_l\cdot\boldsymbol{\sigma}_i}{m_l m_i}
     +\frac{\boldsymbol{\sigma}_l\cdot\boldsymbol{\sigma}_j}{m_l m_j}\right)
+2\,d^{abc}\,\lambda_1^a\lambda_2^b\lambda_3^c
\sum_{\text{cyc}(l,i,j)}
\frac{s(l)}{m_l M_l}
\left(\frac{\boldsymbol{\sigma}_l\cdot\boldsymbol{\sigma}_i}{m_i}
     +\frac{\boldsymbol{\sigma}_l\cdot\boldsymbol{\sigma}_j}{m_j}\right)
 . \nonumber
\end{align}
\end{widetext}
Here $M_i=k\,m_i$ ($k>1$) and $k$ is absorbed into the couplings.
The values of the three strengths $A$, $B$, and $C$ are specified in Sec.~\ref{subsec:hadron_fit}.

\subsection{Fixing parameters to ordinary-hadron masses}
\label{subsec:hadron_fit}

The parameters $m_{u,d}$, $m_s$, $m_c$, $\kappa$, $\sigma$, $D$, $\alpha$, and $\beta$ are fitted separately in 2BD, III, and TGE to a common set of ground-state mesons and baryons using the Gaussian expansion method (GEM) \cite{Hiyama:2003cu}.
The Gaussian expansion method is used to solve the two-body and three-body quark systems. For mesons,
the wave function for the relative coordinate is  expanded by $S$-wave Gaussians of 20 different range parameters, while baryons are calculated with 10 Gaussians for each Jacobi coordinate and all three rearrangement sets.
The common parameters are listed in Table~\ref{tab:quark_model_parameters}.

% REVISION-BEGIN: parameter choices moved from II.A
In III, we take $p_{ij}=0.4$ for light-flavor pairs and $p_{ij}=0$ for pairs containing the charm quark.
We take $p_{ijk}=0.4$ only for triplets involving the three light flavors $u,d,s$, with antiquark legs treated by charge conjugation.
We use $U_0^{(2)}=-5.3526(\hbar c)^3$, fixed from the $N$--$\Delta$ splitting.
The associated three-body coupling is $V_0=1.8133\times10^{-12}~\mathrm{MeV}^{-5}(\hbar c)^6$. 
The two- and three-body couplings are related by
\begin{equation}
    U_0^{(2)}
    =
    -V_0 K m_{u,d}^{\,2}m_s,
    \qquad
    K
    =
    -\frac{\langle\bar q q\rangle}
    {m_{u,d}-m_{u,d}^{(c)}} ,
    \label{eq:U0_V0_relation}
\end{equation}
where we use
$\langle\bar q q\rangle=-(250~\mathrm{MeV})^3$
and neglect the light current-quark mass.

In TGE, the strengths are fixed together with the common parameters by the ordinary-hadron fit as $A=-(164.14~\mathrm{MeV})^2$, $B=+(159.61~\mathrm{MeV})^6$, and $C=-(146.31~\mathrm{MeV})^4$, with the corresponding coupling scales being of similar hadronic size.
% REVISION-END

For a set of $N_h$ fitted hadrons, we quote the unweighted root-mean-square error (RMSE)
\begin{equation}
\mathrm{RMSE}=\bigg[\frac{1}{N_h}\sum_{h=1}^{N_h}\left(M_h^{\rm th}-M_h^{\rm exp}\right)^2\bigg]^{1/2}.
\label{eq:fit_rmse}
\end{equation}
The resulting spectra are shown in Table~\ref{tab:fit_spectrum_III_TGE}.
The RMSE values are $13.3~\mathrm{MeV}$ for 2BD, $12.0~\mathrm{MeV}$ for III, and $2.5~\mathrm{MeV}$ for TGE.
The parameters are fixed by a global fit to the selected ordinary meson and baryon masses in the $u,d,s,c$ flavor sector.
The resulting Hamiltonians are then applied to the $T_{cs0}$ system.

\begin{table}[t]
\caption{Common constituent-quark-model parameters used in 2BD, III, and TGE.}
\label{tab:quark_model_parameters}
\small
\setlength{\tabcolsep}{5pt}
\begin{ruledtabular}
\begin{tabular}{lrrr}
Parameter & 2BD & III & TGE \\
\hline
$m_{u,d}$ [MeV]        & 317.6 & 329.2 & 301.0 \\
$m_s$ [MeV]            & 578.4 & 573.8 & 554.0 \\
$m_c$ [MeV]            & 1843.4 & 1829.2 & 1813.8 \\
$\kappa$ [MeV\,fm]     & 138.4 & 131.3 & 100.9 \\
$\sigma$ [MeV/fm]      & 601.7 & 632.6 & 770.1 \\
$D$ [MeV]              & 614.8 & 629.2 & 772.2 \\
$\alpha$ [MeV]         & 217.0 & 242.0 & 203.1 \\
$10^3\beta$            & 166.7 & 146.9 & 208.4 \\
\end{tabular}
\end{ruledtabular}
% Full-precision computation inputs (unchanged; beta below is not rescaled):
% Model: m_ud, m_s, m_c, kappa, sigma, D, alpha, beta
% 2BD: 317.621917, 578.421172, 1843.414537, 138.420599, 601.711069, 614.759334, 216.960505, 0.166693590
% III: 329.235398, 573.823219, 1829.167393, 131.283881, 632.577157, 629.202359, 242.014077, 0.146865886
% TGE: 301.040884, 554.025912, 1813.764562, 100.922100, 770.080430, 772.182848, 203.111897, 0.208403000
\end{table}

\begin{table}[t]
\caption{
Experimental and fitted ground-state hadron masses for 2BD, III, and TGE.
All masses and mass differences are given in MeV.
We define $\Delta M=M_{\rm fit}-M_{\rm exp}$.
The RMSE values evaluated from the 17 states are $13.3$, $12.0$, and $2.5~\mathrm{MeV}$ for 2BD, III, and TGE, respectively.
The residuals and RMSE values are calculated before rounding.
}
\label{tab:fit_spectrum_III_TGE}
\scriptsize
\setlength{\tabcolsep}{2.2pt}
\begin{ruledtabular}
\begin{tabular}{lrrrrrrr}
State
& $M_{\rm exp}$
& \multicolumn{2}{c}{2BD}
& \multicolumn{2}{c}{III}
& \multicolumn{2}{c}{TGE}
\\
\cline{3-4}\cline{5-6}\cline{7-8}
&
&
$M_{\rm fit}$ & $\Delta M$
&
$M_{\rm fit}$ & $\Delta M$
&
$M_{\rm fit}$ & $\Delta M$
\\
\hline

$\eta_c$
& 2983.6
& 2982.4 & $-1.2$
& 2985.5 & $+1.9$
& 2983.8 & $+0.2$
\\

$J/\psi$
& 3096.9
& 3097.6 & $+0.7$
& 3100.9 & $+4.0$
& 3096.9 & $0.0$
\\

$D$
& 1864.8
& 1866.7 & $+1.9$
& 1862.8 & $-2.0$
& 1865.6 & $+0.8$
\\

$D^*$
& 2010.3
& 2008.3 & $-2.0$
& 2021.2 & $+10.9$
& 2008.6 & $-1.7$
\\

$\pi$
& 139.6
& 127.7 & $-11.9$
& 137.2 & $-2.4$
& 138.1 & $-1.5$
\\

$\rho$
& 775.1
& 736.2 & $-38.9$
& 737.9 & $-37.2$
& 772.2 & $-2.9$
\\

$K$
& 493.7
& 495.6 & $+2.0$
& 499.4 & $+5.7$
& 497.0 & $+3.3$
\\

$K^*$
& 891.7
& 879.8 & $-11.9$
& 879.6 & $-12.1$
& 895.0 & $+3.4$
\\

$p$
& 938.3
& 960.7 & $+22.4$
& 950.7 & $+12.4$
& 940.7 & $+2.5$
\\

$\Delta$
& 1232
& 1250.2 & $+18.2$
& 1248.9 & $+16.9$
& 1232.2 & $+0.2$
\\

$\Sigma$
& 1197.5
& 1198.4 & $+1.0$
& 1194.8 & $-2.7$
& 1192.3 & $-5.2$
\\

$\Lambda$
& 1115.7
& 1123.4 & $+7.7$
& 1114.1 & $-1.6$
& 1115.4 & $-0.3$
\\

$\Sigma_c$
& 2454.0
& 2441.4 & $-12.5$
& 2446.5 & $-7.5$
& 2450.7 & $-3.3$
\\

$\Lambda_c$
& 2286.5
& 2290.6 & $+4.2$
& 2280.0 & $-6.5$
& 2288.9 & $+2.4$
\\

$\Xi_{cc}$
& 3621.5
& 3630.5 & $+9.0$
& 3615.8 & $-5.7$
& 3619.5 & $-2.0$
\\

$\Sigma^*$
& 1383.7
& 1382.4 & $-1.3$
& 1390.9 & $+7.2$
& 1385.1 & $+1.4$
\\

$\Sigma_c^*$
& 2518.5
& 2510.7 & $-7.8$
& 2528.0 & $+9.5$
& 2522.7 & $+4.3$
\\

\end{tabular}
\end{ruledtabular}
\end{table}

The different fit qualities are relevant to the subsequent pole calculation because the same parameters determine not only the bare compact eigenvalues but also the meson thresholds, internal wave functions, and compact--continuum transition vertices.
Consequently, the difference between two models cannot be identified with the expectation value of the explicit three-body operator alone.
It also includes the correlated change of the refitted two-body background.

It is also useful to compare the fitted central-potential parameters with the conventional $q\bar q$ Cornell scales.
For a color-singlet \(q\bar q\) pair, the color factor in Eq.~\eqref{eq:central_potential} reduces the central interaction to \(V^C(r)=-\kappa/r+\sigma r-D\).
The conventional Cornell potential uses a dimensionless Coulomb coefficient \(\kappa_{\rm C}=0.52\) and a confinement length \(a=2.34~\mathrm{GeV}^{-1}\), corresponding to \(\sigma_{\rm C}=1/a^2\simeq0.183~\mathrm{GeV}^2\) \cite{Eichten1978Charmonium,Bali2001QCDForces}.
In the same units, the fitted pairs \((\kappa,\sigma)\) are \((0.701,\,0.119~\mathrm{GeV}^2)\), \((0.665,\,0.125~\mathrm{GeV}^2)\), and \((0.511,\,0.152~\mathrm{GeV}^2)\) for 2BD, III, and TGE, respectively.
Thus, among the three independently fitted parameter sets, TGE yields the central-potential parameters closest to the conventional Cornell scales.

A complementary comparison can be made for the color-spin interaction.
Matching the heavy-mass contact limit of the Gaussian-smeared \(V^{CS}\) used here to the standard OGE hyperfine interaction gives the effective normalization \(\alpha_s^{CS}=9/4=2.25\), whereas the Coulomb term gives \(\alpha_s^{C}=3\kappa/(4\hbar c)\).
The corresponding values of \(\alpha_s^{C}\) are approximately \(0.526\), \(0.499\), and \(0.384\) for 2BD, III, and TGE, respectively.
In 2BD and TGE, the full color-spin strength is carried by \(V^{CS}\), while in III the light-quark hyperfine interaction is shared between the OGE-like term and the instanton-induced two-body interaction.
For \(p=0.4\), the coefficient of the OGE-like term corresponds to the nominal normalization \((1-p)\alpha_s^{CS}=1.35\), bringing it closer to \(\alpha_s^{C}\) than in 2BD or TGE.
This behavior is consistent with the instanton-induced two-body interaction carrying part of the short-range light-quark hyperfine splitting.
The Cornell and color-spin comparisons therefore provide complementary indicators of the fitted central and spin-dependent interactions.
The remaining mismatch is also sensitive to the restricted color-spin parametrization used here.
Allowing the normalization and spatial range of the smeared hyperfine interaction to vary independently provides additional freedom to reduce this difference, as demonstrated in Ref.~\cite{Baek2026ThreeBodyForces}.

\subsection{Basis of the bare compact space ($P$)}
\label{subsec:compact_basis}

We label the constituents as $\bar u(1)\bar d(2)c(3)s(4)$ and use the three Jacobi rearrangements associated with the pairings $\mathcal C=a:(12)(34)$, $\mathcal C=b:(13)(24)$, and $\mathcal C=c:(14)(23)$.
For a rearrangement $\mathcal C=(ij)(kl)$, the coordinates are defined by
\begin{align}
&\mathbf x_{\mathcal C}=\frac{\mathbf r_i-\mathbf r_j}{\sqrt{2}},\qquad 
\mathbf y_{\mathcal C}=\frac{\mathbf r_k-\mathbf r_l}{\sqrt{2}},\\
&\mathbf z_{\mathcal C}=\mathbf R_{ij}-\mathbf R_{kl},
\qquad
\mathbf R_{ij}=\frac{m_i\mathbf r_i+m_j\mathbf r_j}{m_i+m_j}.
\end{align}
The three coordinate sets are related by linear transformations $(\mathbf{x}_\mathcal{C},\mathbf{y}_\mathcal{C},\mathbf{z}_\mathcal{C},\mathbf{R}_{\rm CM})^T=U_{\mathcal{CC'}}(\mathbf{x}_\mathcal{C'},\mathbf{y}_\mathcal{C'},\mathbf{z}_\mathcal{C'},\mathbf{R}_{\rm CM})^T$ with unit Jacobian.

We use only the orbital sector with \((l_x,l_y,l_z)=(0,0,0)\), which will be denoted by \(SSS\).
For each Jacobi rearrangement \(\mathcal C=a,b,c\), the corresponding spatial Gaussian basis is written as
\begin{equation}
\Phi_{A,\mathrm{SSS}}^{(\mathcal C)}
(\mathbf x_{\mathcal C},\mathbf y_{\mathcal C},\mathbf z_{\mathcal C})
=
\mathcal N_A
e^{
-\nu_x^{(A)}x_{\mathcal C}^2
-\nu_y^{(A)}y_{\mathcal C}^2
-\nu_z^{(A)}z_{\mathcal C}^2}.
\end{equation}
Eight Gaussian ranges are used for each of \(\mathbf x_{\mathcal C}\), \(\mathbf y_{\mathcal C}\), and \(\mathbf z_{\mathcal C}\), with \((\nu^{(A)})^{-1/2}\) distributed between \(0.15\) and \(6.5~\mathrm{fm}\).
No independent \(PPS\), \(PSP\), or \(SPP\) orbital basis functions are included in the bare compact diagonalization.

For the $S$-wave \((I,J^P)=(0,0^+)\) \(\bar u\bar d c s\) system, the color-spin-isospin basis states are
\begin{align}
\lvert \mathrm{CSI}_1\rangle
&=
\lvert I=0\rangle
\otimes
\lvert \mathbf 3_{12}\bar{\mathbf 3}_{34}\rangle_C
\otimes
\lvert [(12)_0(34)_0]_0\rangle_S,
\label{eq:CSI1}
\\
\lvert \mathrm{CSI}_2\rangle
&=
\lvert I=0\rangle
\otimes
\lvert \mathbf 3_{12}\bar{\mathbf 3}_{34}\rangle_C
\otimes
\lvert [(12)_1(34)_1]_0\rangle_S,
\label{eq:CSI2}
\\
\lvert \mathrm{CSI}_3\rangle
&=
\lvert I=0\rangle
\otimes
\lvert \bar{\mathbf 6}_{12}\mathbf 6_{34}\rangle_C
\otimes
\lvert [(12)_0(34)_0]_0\rangle_S,
\label{eq:CSI3}
\\
\lvert \mathrm{CSI}_4\rangle
&=
\lvert I=0\rangle
\otimes
\lvert \bar{\mathbf 6}_{12}\mathbf 6_{34}\rangle_C
\otimes
\lvert [(12)_1(34)_1]_0\rangle_S.
\label{eq:CSI4}
\end{align}
In the isospin formalism, the \(I=0\) light-antiquark flavor wave function is antisymmetric under \(1\leftrightarrow2\), while the \(SSS\) spatial wave function is symmetric.
Then the Pauli exclusion principle requires the color-spin part to be symmetric under the same exchange, 
{\it i.e.}, for the exchange of the particle 1 and 2 in the color-spin space, $P_{12}^{CS}$, 
the four basis states should satisfy
\begin{align*}
P_{12}^{CS}(\mathrm{CSI}_1)=
P_{12}^{CS}(\mathrm{CSI}_4)=+1,\\
P_{12}^{CS}(\mathrm{CSI}_2)=
P_{12}^{CS}(\mathrm{CSI}_3)=-1.
\end{align*}
Consequently, only \(\mathrm{CSI}_1\) and \(\mathrm{CSI}_4\) are allowed in the present \(SSS\) bare compact space.

The \(a\)-set functions are individually symmetric under \(1\leftrightarrow2\).
For the \(b\)- and \(c\)-set rearrangements, which are interchanged by this operation, we use the symmetric combination
\begin{equation}
\Phi_{bc,A,\mathrm{SSS}}^{(+)}
\propto
\Phi_{A,\mathrm{SSS}}^{(b)}
+
\widetilde{\Phi}_{A,\mathrm{SSS}}^{(c)},
\label{eq:bc_symmetric_basis}
\end{equation}
where the tilde denotes the \(1\leftrightarrow2\)-transformed function with the corresponding Gaussian ranges.
The bare compact basis thus consists of the $a$-set and symmetric $b+c$ $SSS$ functions combined with $\mathrm{CSI}_1$ and $\mathrm{CSI}_4$.
These square-integrable functions define the bare compact states, while the scattering boundary conditions are introduced through the two-meson continuum space in Sec.~\ref{sec:coupled_channel}.
The overlap between the two basis spaces is included in the coupled-channel equation.

The bare compact states are obtained from the generalized eigenvalue problem using the GEM \cite{Hiyama:2003cu}
\begin{equation}
H_{PP}c_P^{(n)}
=
M_n^{(0)}\mathcal O_{PP}c_P^{(n)},
\quad
c_P^{(m)\dagger}\mathcal O_{PP}c_P^{(n)}
=
\delta_{mn}.
\label{eq:compact_generalized_eigenvalue}
\end{equation}
Here, $\mathcal O_{PP}$ represents the matrix of the overlap integrals of the basis states. 
The corresponding bare compact state is
\begin{equation}
\ket{\Psi_n^{P}}
=
\sum_A
\big(c_P^{(n)}\big)_A
\ket{B_A^{P}},
\qquad
\braket{\Psi_m^{P}|\Psi_n^{P}}
=
\delta_{mn},
\label{eq:bare_compact_state}
\end{equation}
where \(A\) collectively label the Gaussian ranges, the Jacobi rearrangement, and the color-spin component.
We retain only eigenstates satisfying
\begin{equation}
r_{\max}^{(n)}
=
\max_{i<j}
\sqrt{
\langle\Psi_n^P\lvert r_{ij}^2\rvert\Psi_n^P\rangle
}
<
1.5~\mathrm{fm}.
\label{eq:compactness_criterion}
\end{equation}
This criterion selects spatially localized bare compact states for the short-distance quark Hamiltonian.
The explicit two-meson continuum space provides the corresponding hadronic scattering degrees of freedom.
The three lowest states satisfying Eq.~\eqref{eq:compactness_criterion} are denoted by seeds~$1$, $2$, and $3$ in increasing order of $M_n^{(0)}$.

\subsection{Bare compact spectrum}
\label{subsec:bare_compact_spectrum}

Table~\ref{tab:compact_seed_states_models} summarizes the selected bare compact states.
Each bare mass is decomposed into expectation values of the corresponding Hamiltonian terms as
\begin{equation}
M_n^{(0)}=\sum_i m_i+T_n+V_n^C+V_{n,\rm pair}^{\rm SD}+V_n^{(3)},
\label{eq:bare_mass_decomposition}
\end{equation}
where $V_{\rm pair}^{\rm SD}=V^{CS}$ in 2BD and TGE, while it denotes the pairwise combination $(1-p)V^{CS}+pV_{\rm III}^{(2)}$ in III.
The three-body column contains $pV_{\rm III}^{(3)}$ in III and $V_{\rm TGE}^{(3)}$ in TGE.
The intercluster distance reported in Table~\ref{tab:compact_seed_states_models} is defined by
\begin{equation}
R_{13|24}^{(n)} =
\sqrt{ \left\langle\Psi_n^P \left| \left(\mathbf R_{13}-\mathbf R_{24}\right)^2 \right| \Psi_n^P \right\rangle}.
\label{eq:R_13_24_definition}
\end{equation}

\begin{table}[t]
\caption{Bare compact states for $(I,J^P)=(0,0^+)$ $\bar u\bar d c s$ in 2BD, III, and TGE.
All energy entries are in MeV and all distances are in fm.}
\label{tab:compact_seed_states_models}
\squeezetable
\resizebox{\columnwidth}{!}{%
\begin{tabular}{ccccccccc}
\hline\hline
$n$
&
Model
&
$M_n^{(0)}$
&
$T_n$
&
$V_n^C$
&
$V_{n,\rm pair}^{\rm SD}$
&
$V_n^{(3)}$
&
$R_{13|24}^{(n)}$
&
$r_{\max}^{(n)}$
\\
\hline

$1$ & 2BD & $2586.25$ & $1047.39$ & $-1015.85$ & $-502.37$ & -- & $0.546$ & $0.883$ \\
$1$ & III  & $2555.73$ & $1056.85$ & $-993.78$  & $-589.37$ & $20.58$ & $0.538$ & $0.864$ \\
$1$ & TGE  & $2666.40$ & $999.26$  & $-894.31$  & $-486.79$ & $78.37$ & $0.555$ & $0.899$ \\
\hline

$2$ & 2BD & $2927.97$ & $791.76$ & $-797.24$ & $-123.63$ & -- & $0.623$ & $0.979$ \\
$2$ & III  & $2911.51$ & $822.36$ & $-796.11$ & $-176.41$ & $0.21$ & $0.599$ & $0.942$ \\
$2$ & TGE  & $2955.67$ & $841.81$ & $-738.78$ & $-132.70$ & $15.47$ & $0.619$ & $0.973$ \\
\hline

$3$ & 2BD & $3087.92$ & $918.15$  & $-579.29$ & $-308.02$ & -- & $0.921$ & $1.200$ \\
$3$ & III  & $3082.80$ & $931.92$  & $-551.28$ & $-369.01$ & $9.71$ & $0.908$ & $1.180$ \\
$3$ & TGE  & $3171.45$ & $1066.33$ & $-565.32$ & $-360.34$ & $60.90$ & $0.861$ & $1.102$ \\
\hline\hline
\end{tabular}%
}
\end{table}

All three Hamiltonians produce one bare compact state near the $D^*K^*$ threshold, while the lower and higher seeds show a stronger model dependence.
The expectation values in Table~\ref{tab:compact_seed_states_models} also show that the shift of a seed between 2BD, III, and TGE is not equal to the direct three-body contribution in that state.
The refitted constituent masses, confinement parameters, color-spin interaction, and wave functions all contribute to the change of $M_n^{(0)}$.
The corresponding states, together with the meson wave functions obtained from the same Hamiltonian, provide the short-distance input to the coupled-channel construction in the next section.

\section{Coupled-channel framework}
\label{sec:coupled_channel}

We next couple the bare compact seeds obtained in Sec.~\ref{sec:compact_model} to the two-meson continuum.
For each of 2BD, III, and TGE, the meson masses, internal meson wave functions, and compact--continuum transition vertices are calculated with the same fitted Hamiltonian.

\subsection{Two-meson continuum space ($Q$) and pion exchange}
\label{subsec:continuum_Q}

For the isoscalar $(I,J^P)=(0,0^+)$ $\bar u\bar d c s$ system, the two-meson continuum space is restricted to $Q=\{DK,D^*K^*\}$, where the $DK$ channel has $L=S=0$, while the $D^*K^*$ channel is projected onto $L=0$ and total spin $S=0$.
A two-meson continuum state in channel $\alpha\in Q$ with relative momentum $p$ is denoted by $\ket{\Phi_{\alpha,p}^{Q,I=0}}$.
The isoscalar state is constructed from the two meson-meson rearrangements as
\begin{equation}
\ket{\Phi_{\alpha,p}^{Q,I=0}}
=
\frac{1}{\sqrt{2}}
\left[
\ket{\Phi_{\alpha,p}^{(13)(24)}}
-
\ket{\Phi_{\alpha,p}^{(23)(14)}}
\right].
\label{eq:isospin_projected_Q_channel}
\end{equation}
(The relative minus sign fixes the phase convention for the isoscalar channel
$(\bar u c)(\bar d s)- (\bar d c)(\bar u s)$.) Here the channel state is given by
%For either rearrangement $\rho\in\{(13)(24),(23)(14)\}$, the channel state is written as
\begin{equation}
\ket{\Phi_{\alpha,p}^{\rho}}
=
\phi_{M_1}^{\rho}
\phi_{M_2}^{\rho}
j_0\!\left(
\frac{pR_{\rho}}{\hbar c}
\right)
\otimes
\ket{\chi_{\alpha,\rho}^{CS}}
\otimes
\ket{F_{\alpha,\rho}},
\label{eq:continuum_channel_state}
\end{equation}
where $R_{\rho}$ is the relative coordinate between the two mesons, and $\ket{\chi_{\alpha,\rho}^{CS}}$ denotes the corresponding color-spin state with each meson in a color singlet.
We adopt the radial $S$-wave normalization
\begin{equation}
\braket{
\Phi_{\alpha,p}^{Q,I=0}
|
\Phi_{\beta,p'}^{Q,I=0}
}
=
\frac{2\pi^2(\hbar c)^3}{p^2}
\delta_{\alpha\beta}
\delta(p-p'),
\label{eq:Q_state_radial_normalization}
\end{equation}
together with the completeness relation
\begin{equation}
\mathbf 1_Q
=
\sum_{\alpha\in Q}
\int_0^\infty
\frac{p^2dp}{2\pi^2(\hbar c)^3}
\ket{\Phi_{\alpha,p}^{Q,I=0}}
\bra{\Phi_{\alpha,p}^{Q,I=0}}.
\label{eq:Q_completeness}
\end{equation}
The free two-meson continuum Hamiltonian is defined by
\begin{align}
H_{QQ}^{(0)}
\ket{\Phi_{\alpha,p}^{Q,I=0}}
&=
E_\alpha^{(0)}(p)
\ket{\Phi_{\alpha,p}^{Q,I=0}},
\nonumber\\
E_\alpha^{(0)}(p)
&=
M_\alpha
+
\frac{p^2}{2\mu_\alpha}.
\label{eq:free_channel_energy}
\end{align}
Here $M_\alpha$ and $\mu_\alpha$ are the threshold mass and reduced mass of channel $\alpha$, respectively.
The threshold masses are constructed from the meson spectrum obtained with the same Hamiltonian used for the bare compact seeds.

The two-meson continuum Hamiltonian is written as
\begin{equation}
H_{QQ}
=
H_{QQ}^{(0)}
+
V_{QQ}^{\pi,\mathrm{long}}.
\label{eq:HQQ_definition}
\end{equation}
The potential $V_{QQ}^{\pi,\mathrm{long}}$ describes the longest-range hadronic interaction, with its range set by the pion mass.
The $DD^*\pi$ and $KK^*\pi$ vertices convert $D$ into $D^*$ and $K$ into $K^*$, respectively, and thereby couple the $DK$ and $D^*K^*$ channels.
The $D^*D^*\pi$ and $K^*K^*\pi$ vertices also generate the diagonal $D^*K^*$ interaction.
This pion-mediated channel coupling supplies the long-range dynamics in $Q$, while the quark Hamiltonians determine the bare compact states and their transition vertices.

We use the Yukawa part of OPE as the explicit long-range interaction in $Q$.
The contactlike contribution from the derivative pion couplings is assigned to the short-distance sector and removed from $V_{QQ}$.
In this minimal construction, the short-distance interaction between the mesons is modeled through the compact quark states and their microscopic transition vertices, which generate the energy-dependent interaction in Eq.~\eqref{eq:H_eff_QQ}.

Heavier exchanges such as $\rho$ and $\omega$ have characteristic ranges $\hbar c/m_V\simeq0.25~\mathrm{fm}$ and can describe short-distance dynamics overlapping with the compact-sector contribution.
Adding an independent vector-meson-exchange potential would therefore require matching the two descriptions to control double counting.
A similar separation into long-range pion exchange and a short-range interaction generated by compact multiquark states~\cite{YamaguchiEtAl2020} was used for hidden-charm and hidden-bottom pentaquarks in Ref.~\cite{Yamaguchi2017}.
The common OPE prescription in 2BD, III, and TGE allows us to compare the effects of the fitted quark Hamiltonians through their bare compact spectra, meson thresholds, and compact--continuum transition vertices.

The required pion vertices are \(DD^*\pi\), \(KK^*\pi\), \(D^*D^*\pi\), and \(K^*K^*\pi\).
We assume a common monopole form factor
\begin{equation}
F(q) = \frac{\Lambda^2-m_\pi^2}{\Lambda^2+q^2},
\label{eq:OPE_form_factor}
\end{equation}
with $\Lambda=1.0~\mathrm{GeV}$ unless otherwise stated.
The cutoff regulates momenta associated with distances shorter than the explicitly included pion tail, while the numerator preserves the residue at the pion pole.
The regulator dependence is examined in Sec.~\ref{subsec:cutoff_dependence}.
The points close to $\Lambda=m_\pi$, where the numerator suppresses the pion interaction, are displayed there as a formal low-cutoff continuation.

Following the sign convention of Ref.~\cite{WangZhu2022}, the nonrelativistic pion-exchange transition potential for \(DK\to D^*K^*\) is
\begin{align}
&V_{DK\to D^*K^*}^{\pi}(\mathbf q)
=
\frac{
g_{DD^*\pi}g_{KK^*\pi}
}{
q^2+m_\pi^2
}\nonumber\\
&\qquad\times \left(
\boldsymbol{\tau}_D\cdot\boldsymbol{\tau}_K
\right)
\left(
\boldsymbol{\epsilon}_{D^*}^{\,*}\cdot\mathbf q
\right)
\left(
\boldsymbol{\epsilon}_{K^*}^{\,*}\cdot\mathbf q
\right)
F^2(q),
\label{eq:OPE_DK_DstarKstar}
\end{align}
where \(\mathbf q=\mathbf p'-\mathbf p\) is the momentum transfer and \(q^2=\mathbf q^2\).
The orbital tensor can be decomposed into its scalar and traceless parts as
\begin{equation}
q_iq_j
=
\underbrace{
\frac{q^2}{3}\delta_{ij}
}_{L=0}
+
\underbrace{
\left(
q_iq_j-\frac{q^2}{3}\delta_{ij}
\right)
}_{L=2}.
\label{eq:q_tensor_decomposition}
\end{equation}
The product of the two vector-meson polarization vectors is decomposed into total-spin \(S=0,1,2\) components according to
\begin{align}
&\epsilon_{D^*,i}^{\,*}\epsilon_{K^*,j}^{\,*}
=
\underbrace{
\frac{1}{3}\delta_{ij}
\left(
\boldsymbol{\epsilon}_{D^*}^{\,*}
\cdot
\boldsymbol{\epsilon}_{K^*}^{\,*}
\right)
}_{S=0} \\&\quad
+
\underbrace{
\frac{1}{2}
\left(
\epsilon_{D^*,i}^{\,*}\epsilon_{K^*,j}^{\,*}
-
\epsilon_{D^*,j}^{\,*}\epsilon_{K^*,i}^{\,*}
\right)
}_{S=1}
\nonumber\\
&\quad+
\underbrace{
\left[
\frac{1}{2}
\left(
\epsilon_{D^*,i}^{\,*}\epsilon_{K^*,j}^{\,*}
+
\epsilon_{D^*,j}^{\,*}\epsilon_{K^*,i}^{\,*}
\right)
-
\frac{1}{3}\delta_{ij}
\left(
\boldsymbol{\epsilon}_{D^*}^{\,*}
\cdot
\boldsymbol{\epsilon}_{K^*}^{\,*}
\right)
\right]\nonumber
}_{S=2}.
\label{eq:polarization_tensor_decomposition}
\end{align}
In the \(L=0\), \(S=0\) channel, the corresponding scalar tensors are \(q_iq_j\to(q^2/3)\delta_{ij}\) and \(\epsilon_{D^*,i}^{\,*}\epsilon_{K^*,j}^{\,*}\to\delta_{ij}/\sqrt{3}\).
Their contraction therefore gives
\begin{equation}
\left.
\left(
\boldsymbol{\epsilon}_{D^*}^{\,*}\cdot\mathbf q
\right)
\left(
\boldsymbol{\epsilon}_{K^*}^{\,*}\cdot\mathbf q
\right)
\right|_{L=0,S=0}
=
\frac{q^2}{3}\delta_{ij}
\frac{\delta_{ij}}{\sqrt{3}}
=
\frac{q^2}{\sqrt{3}}.
\label{eq:DK_DstarKstar_L0S0_projection}
\end{equation}

The momentum dependence generated by the derivative vertices can then be separated as
\begin{equation}
\frac{q^2}{q^2+m_\pi^2}
=
1
-
\frac{m_\pi^2}{q^2+m_\pi^2}.
\label{eq:OPE_contact_decomposition}
\end{equation}
In the absence of the form factor, the first term is momentum independent and produces a contact interaction in coordinate space.
For finite \(\Lambda\), it instead represents a contactlike contribution smeared over a distance of order \(\Lambda^{-1}\).
The second term contains the pion pole and generates the long-range Yukawa behavior,
\begin{equation}
\int
\frac{d^3q}{(2\pi)^3}
\frac{
e^{i\mathbf q\cdot\mathbf r}
}{
q^2+m_\pi^2
}
=
\frac{
e^{-m_\pi r}
}{
4\pi r
}.
\label{eq:Yukawa_transform}
\end{equation}
As was mentioned above, we assign the first term in Eq.~\eqref{eq:OPE_contact_decomposition} to the unresolved short-distance interaction and retain only the pion-pole term,
\begin{equation}
\frac{q^2}{q^2+m_\pi^2}F^2(q)
\longrightarrow
-
\frac{m_\pi^2}{q^2+m_\pi^2}F^2(q).
\label{eq:contact_subtraction}
\end{equation}
Defining the isospin factor by $C_I^\pi
\equiv
\left\langle I\left|
\boldsymbol{\tau}_D\cdot\boldsymbol{\tau}_K
\right|I\right\rangle$, 
the resulting long-range transition potential becomes
\begin{equation}
V_{DK\to D^*K^*}^{\pi,\mathrm{long}}(\mathbf q)=-C_I^\pi
\frac{g_{DD^*\pi}g_{KK^*\pi}}{\sqrt{3}}
\frac{m_\pi^2}{q^2+m_\pi^2}F^2(q).
\label{eq:V12_LR}
\end{equation}
The reverse transition \(D^*K^*\to DK\) is given by the same potential.
At this order, the diagonal \(DK\to DK\) pion-exchange potential vanishes because the leading pseudoscalar-pseudoscalar-pion vertices \(DD\pi\) and \(KK\pi\) are absent.

For the diagonal \(D^*K^*\to D^*K^*\) channel, the pion-exchange operator is
\begin{align}
&V_{D^*K^*\to D^*K^*}^{\pi}(\mathbf q)
=
\frac{ g_{D^*D^*\pi}g_{K^*K^*\pi} }{ q^2+m_\pi^2}
\nonumber\\&\qquad\times\left(
\boldsymbol{\tau}_D\cdot\boldsymbol{\tau}_K
\right)
\left( \mathbf S_{D^*}\cdot\mathbf q \right)
\left( \mathbf S_{K^*}\cdot\mathbf q \right)
F^2(q),
\label{eq:OPE_DstarKstar_diagonal}
\end{align}
where \(\mathbf S_{D^*}\) and \(\mathbf S_{K^*}\) are the spin-one operators.
For the \(L=0\), \(S=0\) component,
\begin{align}
&\left\langle
L=0,S=0
\left|
\left(
\mathbf S_{D^*}\cdot\mathbf q
\right)
\left(
\mathbf S_{K^*}\cdot\mathbf q
\right)
\right|
L=0,S=0
\right\rangle\nonumber\\
&\qquad =
\frac{q^2}{3}
\left\langle
S=0
\left|
\mathbf S_{D^*}\cdot\mathbf S_{K^*}
\right|
S=0
\right\rangle=
-\frac{2}{3}q^2,
\label{eq:DstarKstar_L0S0_projection}
\end{align}
where $\left\langle
\mathbf S_{D^*}\cdot\mathbf S_{K^*}
\right\rangle_{S=0}=-2$.
After removing the short-range contactlike piece according to Eq.~\eqref{eq:contact_subtraction}, the diagonal long-range potential is
\begin{equation}
V_{D^*K^*\to D^*K^*}^{\pi,\mathrm{long}}(\mathbf q)
=
\frac{2}{3}
C_I^\pi
g_{D^*D^*\pi}g_{K^*K^*\pi}
\frac{
m_\pi^2
}{
q^2+m_\pi^2
}
F^2(q).
\label{eq:V22_LR}
\end{equation}

The \(S\)-wave momentum space potentials are obtained by angular averaging ($q^2=p'^2+p^2-2p'pz$),
\begin{equation}
V_{\alpha\beta}^{I,\mathrm{long}}(p',p)
=
\frac{1}{2}
\int_{-1}^{1}dz\,
V_{\alpha\beta}^{I,\mathrm{long}}(\mathbf q).
\label{eq:S_wave_projection_OPE}
\end{equation}
We define the dimensionless projected Yukawa function by
\begin{equation}
\mathcal Y_\pi(p',p)
=
\frac{1}{2}
\int_{-1}^{1}dz\,
\frac{
m_\pi^2
}{
q^2+m_\pi^2
}
F^2(q).
\label{eq:Ypi_definition}
\end{equation}
The potential components are therefore
\begin{align}
&V_{DK\to D^*K^*}^{I,\mathrm{long}}(p',p)
=
-\frac{1}{\sqrt{3}}
C_I^\pi
(\hbar c)^3
g_{DD^*\pi}g_{KK^*\pi}
\mathcal Y_\pi(p',p),\nonumber
\\
&V_{D^*K^*\to D^*K^*}^{I,\mathrm{long}}(p',p)
=
\frac{2}{3}
C_I^\pi
(\hbar c)^3
g_{D^*D^*\pi}g_{K^*K^*\pi}
\mathcal Y_\pi(p',p).
\label{eq:V22_projected}
\end{align}
For the form factor in Eq.~\eqref{eq:OPE_form_factor}, the angular integral has the following analytic form.
\begin{align}
&\mathcal Y_\pi(p',p)
=
\frac{m_\pi^2}{4p'p}
\bigg[
\ln\!\bigg(
\frac{(p'+p)^2+m_\pi^2}{(p'+p)^2+\Lambda^2}
\frac{(p'-p)^2+\Lambda^2}{(p'-p)^2+m_\pi^2}
\bigg)\nonumber\\
&+
(\Lambda^2-m_\pi^2)
\bigg(
\frac{1}{(p'+p)^2+\Lambda^2}
-
\frac{1}{(p'-p)^2+\Lambda^2}
\bigg)
\bigg].
\label{eq:Ypi_analytic}
\end{align}
With the channel ordering $\alpha=(DK,D^*K^*)$, the long-range pion-exchange potential is given below.
\begin{align}
&V_{QQ}^{\pi,\mathrm{long}}(p',p)
=
C_{I=0}^\pi(\hbar c)^3\mathcal Y_\pi(p',p) \nonumber \\
&\times \begin{pmatrix}
0 & -g_{DD^*\pi}g_{KK^*\pi}/\sqrt{3}
\\
-g_{DD^*\pi}g_{KK^*\pi}/\sqrt{3}
& (2/3)g_{D^*D^*\pi}g_{K^*K^*\pi}
\end{pmatrix}.
\label{eq:VQQ_pion_long}
\end{align}
The factor $(\hbar c)^3$ in Eq.~\eqref{eq:VQQ_pion_long} follows from the radial normalization in Eq.~\eqref{eq:Q_state_radial_normalization} when the momentum variables are expressed in MeV.
We use the couplings $g_D=0.57$, $g_K=1.12$, and $f_\pi=92.4~\mathrm{MeV}$.
\begin{align}
g_{DD^*\pi}
&=
\frac{g_D}{2f_\pi}
=
3.084\times10^{-3}~\mathrm{MeV}^{-1},
\nonumber\\
g_{KK^*\pi}
&=
\frac{g_K}{2f_\pi}
=
6.061\times10^{-3}~\mathrm{MeV}^{-1}.
\label{eq:OPE_couplings}
\end{align}
We further take $g_{D^*D^*\pi}=g_{DD^*\pi}$ and $g_{K^*K^*\pi}=g_{KK^*\pi}$ in the present approximation \cite{WangZhu2022}.

\subsection{Compact--continuum transition vertices}
\label{subsec:PQ_transition}

The bare compact states and the two-meson channel states are not exactly orthogonal.
We therefore define the Hamiltonian and overlap transition vertices between a bare compact seed \(\ket{\Psi_m^P}\) and a two-meson continuum state separately:
\begin{align}
K_{m\alpha}^{PQ}(p)
&\equiv
\bra{\Psi_m^P}
H_X
\ket{\Phi_{\alpha,p}^{Q,I=0}},
\nonumber\\
\mathcal O_{m\alpha}^{PQ}(p)
&\equiv
\braket{
\Psi_m^P
|
\Phi_{\alpha,p}^{Q,I=0}
}.
\label{eq:PQ_vertices}
\end{align}
The reverse vertices \(K_{\alpha n}^{QP}(p)\) and \(\mathcal O_{\alpha n}^{QP}(p)\) are defined analogously by interchanging the bra and ket.
Here \(H_X\) denotes the same microscopic four-quark Hamiltonian used in the bare compact diagonalization for \(X\in\{\mathrm{2BD},\mathrm{III},\mathrm{TGE}\}\).
For real momenta $p$, Hermiticity implies $K^{PQ} = \left(K^{QP}\right)^\dagger$ and $\mathcal O^{PQ}=\left(\mathcal O^{QP}\right)^\dagger$.

Because the bare compact and two-meson continuum bases are nonorthogonal, the off-diagonal block of the generalized eigenvalue equation is not \(K\) alone, but the combination appearing in \(H-E\mathcal O\).
We therefore define the generalized transition vertices
\begin{align}
\mathcal W_{\alpha n}^{QP}(E;p)
&=
K_{\alpha n}^{QP}(p)
-
E\mathcal O_{\alpha n}^{QP}(p),
\nonumber\\
\mathcal W_{m\alpha}^{PQ}(E;p)
&=
K_{m\alpha}^{PQ}(p)
-
E\mathcal O_{m\alpha}^{PQ}(p).
\label{eq:W_PQ}
\end{align}

The physical interpretation is most transparent on the real axis.
Let \(H_\alpha^{(0)}\) denote the free two-meson Hamiltonian in channel \(\alpha\),
\begin{align}
H_\alpha^{(0)}
\ket{\Phi_{\alpha,p}^{Q,I=0}}
&=
E_\alpha^{(0)}(p)
\ket{\Phi_{\alpha,p}^{Q,I=0}},
\nonumber\\
E_\alpha^{(0)}(p)
&=
M_\alpha+\frac{p^2}{2\mu_\alpha}.
\label{eq:free_channel_hamiltonian_vertex}
\end{align}
At the corresponding free-channel energy, the generalized vertex satisfies
\begin{align}
\mathcal W_{m\alpha}^{PQ}
\!\big(E_\alpha^{(0)}(p);p\big)
&=
K_{m\alpha}^{PQ}(p)
-
E_\alpha^{(0)}(p)
\mathcal O_{m\alpha}^{PQ}(p)
\nonumber\\
&=
\bra{\Psi_m^P}
\big(
H_X-H_\alpha^{(0)}
\big)
\ket{\Phi_{\alpha,p}^{Q,I=0}}.
\label{eq:residual_transition_vertex}
\end{align}
Thus \(\mathcal W\) represents the microscopic interaction that converts a compact four-quark configuration into a free two-meson configuration after subtracting the free propagation already assigned to the two-meson continuum space.
At complex \(E\), \(\mathcal W(E;p)\) is the analytic continuation of this transition vertex and is the quantity that enters the pole equation.

The vertices \(K\) and \(\mathcal O\) are calculated from the fitted quark-model wave functions, while the pole search includes the explicit energy dependence of \(\mathcal W\).
An auxiliary parameter \(\lambda\) is introduced by scaling the Hamiltonian and overlap vertices simultaneously:
\begin{align}
K^{PQ},K^{QP}
&\longrightarrow
\lambda K^{PQ},\lambda K^{QP},
\nonumber\\
\mathcal O^{PQ},\mathcal O^{QP}
&\longrightarrow
\lambda \mathcal O^{PQ},\lambda \mathcal O^{QP}.
\label{eq:g0_scaling}
\end{align}
Varying $\lambda$ from $0$ to $1$ follows the continuous evolution from the uncoupled system to the calculated compact--continuum interaction.
At $\lambda =0$ the bare compact and two-meson continuum blocks decouple, while $\lambda =1$ uses the calculated Hamiltonian and overlap vertices.
Scaling both off-diagonal blocks defines the branch-tracking prescription in the nonorthogonal basis.

\subsection{Pole equation and analytic continuation}
\label{subsec:pole_equation}

In the orthonormal bare compact seed basis of Eq.~\eqref{eq:bare_compact_state}, we now solve the generalized eigenvalue equation in the $P\oplus Q$ space, where the superscript $R$ denotes the right eigenvector,
\begin{equation}
    H\Psi_{\rm pole}^R=E_{\rm pole}\mathcal{O}\Psi_{\rm pole}^R
\end{equation}
with
\begin{align}
&H
=\begin{pmatrix}
M^{(0)} & \lambda K^{PQ}
\\
\lambda K^{QP} & H_{QQ}
\end{pmatrix}, \qquad \mathcal{O}
=\begin{pmatrix}
\mathbf 1_P & \lambda \mathcal O^{PQ}
\\
\lambda \mathcal O^{QP} & \mathbf 1_Q
\end{pmatrix},\nonumber \\
&\qquad\qquad\quad \Psi_\text{pole}^R=\big(\Psi(E_\text{pole})_P,\Psi(E_\text{pole})_Q\big)^T. \label{eq:full_generalized_PQ_equation}
\end{align}
The compact component \(\Psi_P^{R}\) is expanded in the bare compact states constructed from the \(\mathrm{CSI}_1\) and \(\mathrm{CSI}_4\) sectors, while \(\Psi_Q^{R}\) is expanded in the \(DK\) and \(D^*K^*\) continuum channels.
We retain the minimal set of color-spin-isospin configurations in both the bare compact and two-meson continuum spaces.
From this point onward, we use coefficient-vector notation for the analytically continued non-Hermitian problem and distinguish the ``left ($L$)'' and ``right ($R$)'' eigenvectors explicitly.

The two block equations can be written as
\begin{align}
[E\mathbf 1_P-M^{(0)}]\Psi^P
&=
\lambda \mathcal W^{PQ}(E)\Psi^Q,
\label{eq:coupled_P_equation}
\\
\left[E\mathbf 1_Q-H_{QQ}\right]\Psi^Q
&=
\lambda \mathcal W^{QP}(E)\Psi^P.
\label{eq:coupled_Q_equation}
\end{align}
At $\lambda =0$, the spectrum separates into the bare compact eigenvalues $M_n^{(0)}$ and the eigenvalues of $H_{QQ}$.
For nonzero $\lambda $, the solutions can therefore be classified by their adiabatic origin, although every full eigenstate generally contains both compact and continuum components.
Eliminating the continuum component gives the energy-dependent effective Hamiltonian in the bare compact space~\cite{SokolovZelevinsky1989,AuerbachZelevinskyVolya2004,Rotter2009}
\begin{equation}
H_{PP}^{\mathrm{eff}}(E)
=
M^{(0)}
+
\lambda ^2\mathcal W^{PQ}(E)G_Q(E)\mathcal W^{QP}(E),
\label{eq:H_eff_PP}
\end{equation}
with $G_Q(E)=\left[E\mathbf1_Q-H_{QQ}\right]^{-1}$.
The corresponding bare compact space equation is
\begin{equation}
\left[E\mathbf 1_P-H_{PP}^{\mathrm{eff}}(E)\right]\Psi^P=0.
\label{eq:P_effective_equation}
\end{equation}
We call a solution a $P$ branch if $E\to M_n^{(0)}$ as $\lambda\to0$.

Alternatively, eliminating the compact component gives the effective Hamiltonian in the two-meson continuum space
\begin{equation}
H_{QQ}^{\mathrm{eff}}(E)
=
H_{QQ}
+
\lambda ^2\mathcal W^{QP}(E)G_P^{(0)}(E)\mathcal W^{PQ}(E).
\label{eq:H_eff_QQ}
\end{equation}
The corresponding two-meson continuum space equation is
\begin{equation}
\left[E\mathbf 1_Q-H_{QQ}^{\mathrm{eff}}(E)\right]\Psi^Q=0.
\label{eq:Q_effective_equation}
\end{equation}
A solution that approaches an eigenvalue $\epsilon_a$ of $H_{QQ}$ as $\lambda \to0$ is referred to as a $Q$ branch.
On a finite momentum grid, these starting points are discretized continuum eigenmodes rather than additional bare compact states.

For the discretized reference-sheet problem, with the sheet label suppressed, the two effective equations are the two Schur-complement representations of the same full generalized eigenvalue problem.
Defining
\begin{equation}
\mathcal D(E)
=
\begin{pmatrix}
E\mathbf 1_P-M^{(0)} & -\lambda \mathcal W^{PQ}(E)
\\
-\lambda \mathcal W^{QP}(E) & E\mathbf 1_Q-H_{QQ}
\end{pmatrix},
\label{eq:full_inverse_operator}
\end{equation}
one obtains, away from singular points of the eliminated block,
\begin{align}
\det\mathcal D
&=
\det\left[E\mathbf 1_Q-H_{QQ}\right]
\det\left[E\mathbf 1_P-H_{PP}^{\mathrm{eff}}(E)\right]\nonumber\\
&=
\det [E\mathbf 1_P-M^{(0)}]
\det\left[E\mathbf 1_Q-H_{QQ}^{\mathrm{eff}}(E)\right]. \label{eq:Schur_complement_factorization}
\end{align}
The two reduced equations give the same pole condition wherever the eliminated block is invertible.
In particular, eliminating the amplitudes in the bare compact space preserves their effect through the energy-dependent term in $H_{QQ}^{\mathrm{eff}}$, with $G_P^{(0)}(E)=[E\mathbf 1_P-M^{(0)}]^{-1}$.
This operation is not equivalent to setting $\lambda =0$.
An amplitude expressed only in meson-channel variables can therefore retain the compact dynamics of the full model.
The labels $P$ branch and $Q$ branch specify the uncoupled-limit connection under the chosen deformation, not mutually exclusive structures of the finite-coupling state.

For resonance poles on a chosen Riemann sheet, the continuum resolvent in the bare compact space equation is analytically continued according to
\begin{equation}
G_Q^{(\boldsymbol\eta)}(E)
=
\left[E\mathbf 1_Q-H_{QQ}\right]_{\boldsymbol\eta}^{-1}.
\label{eq:GQ_analytic_continuation}
\end{equation}
The inverse propagator for the $P$ branches is then defined as
\begin{equation}
D_{mn}^{(\boldsymbol\eta)}(E)
=
\big(E-M_n^{(0)}\big)\delta_{mn}
-\lambda ^2\Sigma_{mn}^{(\boldsymbol\eta)}(E).
\label{eq:D_matrix}
\end{equation}
The corresponding continuum self-energy is
\begin{align}
\Sigma_{mn}^{(\boldsymbol\eta)}(E)
&=
\sum_{\alpha,\beta\in Q}
\int_0^\infty\frac{p^2dp}{2\pi^2(\hbar c)^3}
\int_0^\infty\frac{p'^2dp'}{2\pi^2(\hbar c)^3}
\label{eq:self_energy}\\
&\quad\times
\mathcal W_{m\alpha}^{PQ}(E;p)
G_{Q,\alpha\beta}^{(\boldsymbol\eta)}(E;p,p')
\mathcal W_{\beta n}^{QP}(E;p').\nonumber
\end{align}
We abbreviate this integral in operator notation as $\mathcal W^{PQ}G_Q^{(\boldsymbol\eta)}\mathcal W^{QP}$, where repeated space indices are integrated over.
The pole positions are determined by
\begin{equation}
\det D^{(\boldsymbol\eta)}(E_{\rm pole})=0.
\label{eq:pole_equation}
\end{equation}
In the figures, the $Q$ branches are shown for comparison with the $P$-branch solutions, but they are not counted as additional compact-seed poles.

For $Q=\{DK,D^*K^*\}$, we use the following sheet notation.
\begin{align}
&\boldsymbol\eta
=
(\eta_{DK},\eta_{D^*K^*}),
\qquad
\eta_\alpha=\pm1,
\nonumber\\
&k_\alpha^{(\boldsymbol\eta)}(E)
=
\eta_\alpha\sqrt{2\mu_\alpha(E-M_\alpha)}.
\label{eq:sheet_momenta}
\end{align}
The reference physical branch is chosen such that $\operatorname{Im}k_\alpha>0$ below threshold.
The nearby unphysical sheet is $(-+)$ between the $DK$ and $D^*K^*$ thresholds and $(--)$ above both thresholds.
The continuum self-energy in Eq.~\eqref{eq:self_energy} is first evaluated on a reference sheet and is denoted by \(\Sigma^{\rm ref}(E)\).
Its momentum space discretization and numerical evaluation are described in Appendix~\ref{app:momentum_discretization}.
The analytic continuation to the other Riemann sheets is then implemented by adding the corresponding on-shell discontinuity terms.

The continuation across an open-channel cut is implemented through the following on-shell discontinuity term.
\begin{equation}
J_{mn}^{\alpha}(E)
=
-i\frac{\mu_\alpha k_\alpha(E)}{\pi(\hbar c)^3}
\Gamma_{m\alpha}^{PQ}\!\left(E;k_\alpha(E)\right)
\Gamma_{\alpha n}^{QP}\!\left(E;k_\alpha(E)\right),
\label{eq:sheet_jump}
\end{equation}
where $\Gamma^{PQ}$ and $\Gamma^{QP}$ are the on-shell vertices dressed by the long-range pion interaction.
They satisfy the Lippmann--Schwinger-type equations
\begin{align}
\Gamma^{QP}(E)
&=
\mathcal W^{QP}(E)
+
V_{QQ}^{\pi,\mathrm{long}}
G_Q^{(0)}(E)
\Gamma^{QP}(E),
\nonumber
\\
\Gamma^{PQ}(E)
&=
\mathcal W^{PQ}(E)
+
\Gamma^{PQ}(E)
G_Q^{(0)}(E)
V_{QQ}^{\pi,\mathrm{long}},
\label{eq:dressed_vertex_PQ}
\end{align}
where $G_Q^{(0)}(E) = \left[E\mathbf 1_Q-H_{QQ}^{(0)} \right]^{-1}$.
Because the analytically continued problem is non-Hermitian, the \(PQ\) and \(QP\) vertices are continued and solved independently rather than being related by complex conjugation.
Their momentum space discretization and evaluation at the complex on-shell momentum are also described in Appendix~\ref{app:momentum_discretization}.
In the absence of continuum rescattering, $V_{QQ}^{\pi,\mathrm{long}}\to0$,
\begin{equation}
\Gamma^{PQ}\to\mathcal W^{PQ},
\qquad
\Gamma^{QP}\to\mathcal W^{QP}.
\label{eq:undressed_vertex_limit}
\end{equation}
With the channel ordering used above, the self-energies on the relevant sheets are given below.
\begin{align}
\Sigma_{mn}^{(-+)}(E)
&=
\Sigma_{mn}^{\rm ref}(E) + J_{mn}^{DK}(E),
\nonumber\\
\Sigma_{mn}^{(--)}(E)
&=
\Sigma_{mn}^{\rm ref}(E) + J_{mn}^{DK}(E) +J_{mn}^{D^*K^*}(E).
\label{eq:self_energy_minus_minus}
\end{align}

The finite width of the $K^*$ is incorporated through the following effective complex-threshold replacement.
\begin{equation}
M_{D^*K^*}
\longrightarrow
M_{D^*K^*}-\frac{i}{2}\Gamma_{K^*}.
\label{eq:complex_DstarKstar_threshold}
\end{equation}
The same replacement is made in both $H_{QQ}^{(0)}$ and $k_{D^*K^*}(E)$.
Unless otherwise stated, we use $\Gamma_{K^*}=47.3~\mathrm{MeV}$, and the sheet assignment for nonzero $\Gamma_{K^*}$ is defined by continuous deformation from the stable-$K^*$ limit.
We parametrize the resulting pole position as follows.
\begin{equation}
E_{\rm pole}=M_R-\frac{i}{2}\Gamma_R,
\qquad
\Gamma_R=-2\operatorname{Im}E_{\rm pole}.
\label{eq:pole_mass_width}
\end{equation}
This effective two-meson prescription incorporates the leading displacement and smearing of the $D^*K^*$ threshold \cite{HanhartKalashnikovaNefediev2010,BaruEtAl2022}.
The $D^*$ is kept stable because its width is negligible on the scale considered here.
An explicit $D^*K\pi$ treatment would extend the calculation to three-body scattering dynamics.

\subsection{Pole-residue decomposition}
\label{subsec:residue_decomposition}

The bare compact and two-meson continuum contributions are compared using the residue of the reduced propagator rather than a wave function normalized separately inside the bare compact space \cite{SekiharaHyodoJido2015}.
At a simple pole, the right and left pole vectors satisfy the following equations.
\begin{equation}
D^{(\boldsymbol\eta)}(E_{\rm pole})\Psi_R=0,
\qquad
\Psi_L^TD^{(\boldsymbol\eta)}(E_{\rm pole})=0.
\label{eq:left_right_pole_vectors}
\end{equation}
The reduced propagator near the pole $E\simeq E_{\rm pole}$ has the following form.
\begin{align}
&\big[D^{(\boldsymbol\eta)}(E)\big]^{-1}
\simeq
\frac{\Psi_R\Psi_L^T}
{(E-E_{\rm pole})\mathcal N},
\nonumber\\
&\mathcal N
=
\Psi_L^TD^{(\boldsymbol\eta)\prime}(E_{\rm pole})\Psi_R.
\label{eq:pole_residue_normalization}
\end{align}
The left and right vertices are analytically continued as functions of the same complex energy, so the bilinear pole normalization does not replace one vertex by the complex conjugate of the other.

Let $P_i$ denote the projector onto bare compact seed $i$, and let $P_\alpha$ denote the channel projector in the two-meson continuum space.
The projectors are written explicitly as
\begin{align}
&(P_i)_{mn}
=
\delta_{mi}\delta_{ni},
\nonumber\\
&P_{DK}
=
\operatorname{diag}(\mathbf 1_{DK},\mathbf 0_{D^*K^*}),
\nonumber \\
&P_{D^*K^*}
=
\operatorname{diag}(\mathbf 0_{DK},\mathbf 1_{D^*K^*}),
\label{eq:seed_channel_projectors}
\end{align}
so that $P_{DK}+P_{D^*K^*}=\mathbf 1_Q$.
Using $\mathcal W'(E)=-\mathcal O$ and $G_Q'(E)=-G_Q^2(E)$, we define the residue contributions below (evaluated at \(E=E_{\rm pole}\)).
\begin{align}
Z_{P,i} &= \mathcal N^{-1}\Psi_L^TP_i\Psi_R,
\nonumber \\
X_\alpha &= \mathcal N^{-1}\lambda ^2 \Psi_L^T  \mathcal W^{PQ}G_QP_\alpha G_Q\mathcal W^{QP} \Psi_R, \nonumber \\
Y_{\rm metric} &= \mathcal N^{-1}\lambda ^2 \Psi_L^T\!\left[ \mathcal O^{PQ}G_Q\mathcal W^{QP}  + \mathcal W^{PQ}G_Q\mathcal O^{QP} \right] \Psi_R, \nonumber \\
C_\alpha^{\rm jump} &= -\mathcal N^{-1}\lambda ^2
\Psi_L^TJ^{\alpha\prime}(E_{\rm pole})\Psi_R.
\label{eq:decomposition}
\end{align}
These terms automatically satisfy the following pole-normalization identity.
\begin{equation}
1 = \sum_iZ_{P,i} +
\sum_{\alpha\in Q} \left(X_\alpha+C_\alpha^{\rm jump}\right) +Y_{\rm metric}.
\label{eq:residue_sum_rule}
\end{equation}
Here $Z_{P,i}$ is the bare compact contribution, $X_\alpha$ is the reference-sheet propagation contribution, and $C_\alpha^{\rm jump}$ is the derivative contribution from continuation across the corresponding channel cut.
The term $Y_{\rm metric}$ accounts for the energy dependence induced by the compact--continuum overlap.

The split between $X_\alpha$ and $C_\alpha^{\rm jump}$ depends on the reference contour of the momentum integral.
If the contour is rotated as $p\to pe^{-i\theta}$ with $\theta>|\arg k_\alpha(E_{\rm pole})|$, the on-shell point lies inside the deformed contour and the discontinuity term $J^\alpha$ is absorbed into the contour integral~\cite{Sekihara2017}.
We therefore use the channel compositeness
\begin{equation}
X_\alpha^{\rm tot}\equiv X_\alpha+C_\alpha^{\rm jump}.
\label{eq:channel_compositeness}
\end{equation}
Because $\Sigma^{(\boldsymbol\eta)}$ is the sum of $\Sigma^{\rm ref}$ and the discontinuity terms in Eq.~\eqref{eq:self_energy_minus_minus}, $X_\alpha^{\rm tot}$ corresponds to the compositeness $X_j=-g_j^2\,dG_j/dE$ of Ref.~\cite{SekiharaHyodoJido2015}, in which the loop function is evaluated on the Riemann sheet of the pole~\cite{HyodoJidoHosaka2012}.
In Ref.~\cite{SekiharaHyodoJido2015}, contributions from the energy dependence of the effective interaction are counted as elementariness.
The term $Y_{\rm metric}$, which arises from $\mathcal W'(E)=-\mathcal O$, is of this type, and we group it with $Z_P$ when the hierarchy is quantified.

These generally complex quantities decompose the pole normalization in the chosen nonorthogonal representation; they are not probabilities or partial decay widths.
To quantify the ambiguity of a probabilistic reading, we use
$U=|Z_P+Y_{\rm metric}|+\sum_\alpha|X_\alpha^{\rm tot}|-1$ and $\tilde X_\alpha=|X_\alpha^{\rm tot}|/(1+U)$~\cite{SekiharaArai2016}, which can be read as probabilities only for $U\ll1$.
For finite $\Gamma_{K^*}$, the $D^*K^*$ contribution describes the effective unstable channel.

The compact contribution also has a direct dynamical meaning.
If the bare mass $M_n^{(0)}$ is varied with the seed wave functions, and hence $K^{PQ}$ and $\mathcal O^{PQ}$, held fixed, then $\partial D^{(\boldsymbol\eta)}/\partial M_n^{(0)}=-P_n$.
Differentiating $D^{(\boldsymbol\eta)}(E_{\rm pole})\Psi_R=0$ with respect to $M_n^{(0)}$ and multiplying by $\Psi_L^T$ from the left, Eq.~\eqref{eq:left_right_pole_vectors} gives
\begin{equation}
\frac{\partial E_{\rm pole}}{\partial M_n^{(0)}}=Z_{P,n}.
\label{eq:ZP_bare_mass_derivative}
\end{equation}
A small $Z_P$ therefore means that the pole position is insensitive to the bare compact masses.
The sum rule~\eqref{eq:residue_sum_rule} expresses the corresponding statement for a common shift: if all bare masses and thresholds are shifted by $\delta$ and $K^{PQ}$ by $\delta\,\mathcal O^{PQ}$, the pole is shifted by $\delta$.

\begin{figure*}[t]
\centering
\includegraphics[width=\textwidth]{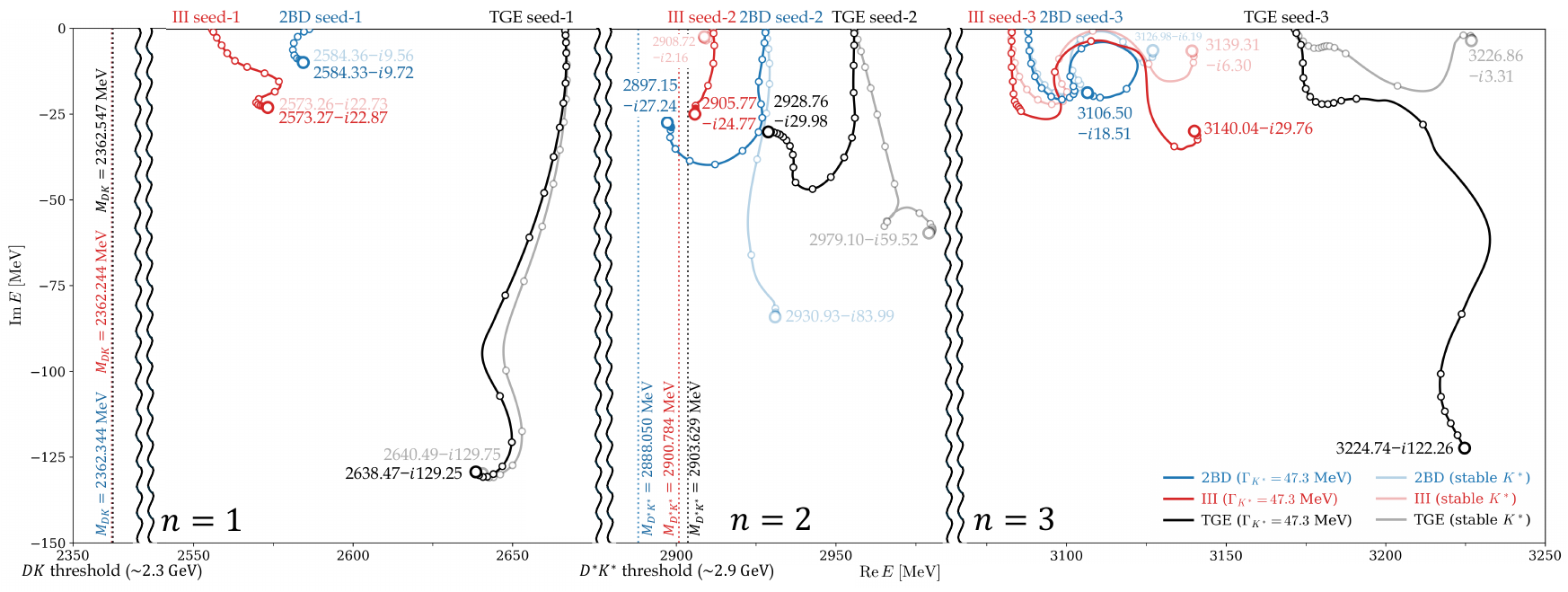}
\caption{
$P$-branch pole trajectories for the $(I,J^P)=(0,0^+)$ $\bar u\bar d c s$ system in 2BD (blue), III (red), and TGE (black).
The three groups correspond to bare compact seeds~$1$, $2$, and $3$ as the auxiliary parameter $\lambda$ increases from $0$ to $1$.
Dark and light curves denote $\Gamma_{K^*}=47.3~\mathrm{MeV}$ and a stable $K^*$, respectively.
Open circles mark sampled $\lambda$ values, arrows indicate increasing $\lambda$, and endpoint labels give the poles at $\lambda=1$.
Vertical dotted lines mark the model-dependent $DK$ and $D^*K^*$ thresholds; horizontal-axis breaks separate the seed regions.
}
\label{fig:main_plot}
\end{figure*}

\section{Pole spectrum and residue structure}
\label{sec:results}

We first compare the pole spectra of 2BD, III, and TGE, and then examine the trajectories, regulator dependence, finite-$K^*$ response, and pole residues.
The auxiliary parameter $\lambda$ is varied from $0$ to $1$, and the finite-width results use $\Gamma_{K^*}=47.3~\mathrm{MeV}$ unless otherwise stated.

\subsection{Pole spectrum and model comparison}
\label{subsec:pole_spectrum_overview}

Figure~\ref{fig:main_plot} compares the $P$-branch trajectories connected to the three bare compact seeds in each Hamiltonian.
At $\lambda=1$, all three Hamiltonians give a seed~$2$ ($n=2$) pole near the $D^*K^*$ threshold:
\begin{align}
E_{\rm pole}^{\rm 2BD}
&=2897.15-i\,27.24~\mathrm{MeV},\nonumber\\
E_{\rm pole}^{\rm III}
&=2905.77-i\,24.77~\mathrm{MeV},\nonumber\\
E_{\rm pole}^{\rm TGE}
&=2928.76-i\,29.98~\mathrm{MeV}.
\label{eq:seed1_pole_endpoints}
\end{align}
The corresponding widths are approximately $54.5$, $49.5$, and $60.0~\mathrm{MeV}$.
Their real parts lie approximately $9.1$, $5.0$, and $25.1~\mathrm{MeV}$ above the respective model $D^*K^*$ thresholds.
Thus the III pole is closest to its threshold, while the TGE pole is farthest above it.

The lower- and higher-mass poles ($n=1$ and 3) show a larger model dependence than the near-threshold pole.
In TGE, the $n=1$ and $n=3$ poles are very broad, with widths of approximately $258.5$ and $244.5~\mathrm{MeV}$, while the corresponding 2BD and III poles have widths of only a few tens of MeV.
The spectrum therefore combines a near-threshold pole of moderate width with a distinctive width pattern for the seed~$1$ and seed~$3$ poles in TGE.
We examine the separate roles of the bare compact Hamiltonian and continuum dressing below.

\subsection{Pole trajectories in 2BD}
\label{subsec:pole_trajectories}

\subsubsection{$P$-branch trajectories}

\begin{figure*}[t!]
\centering
\includegraphics[width=0.95\textwidth]{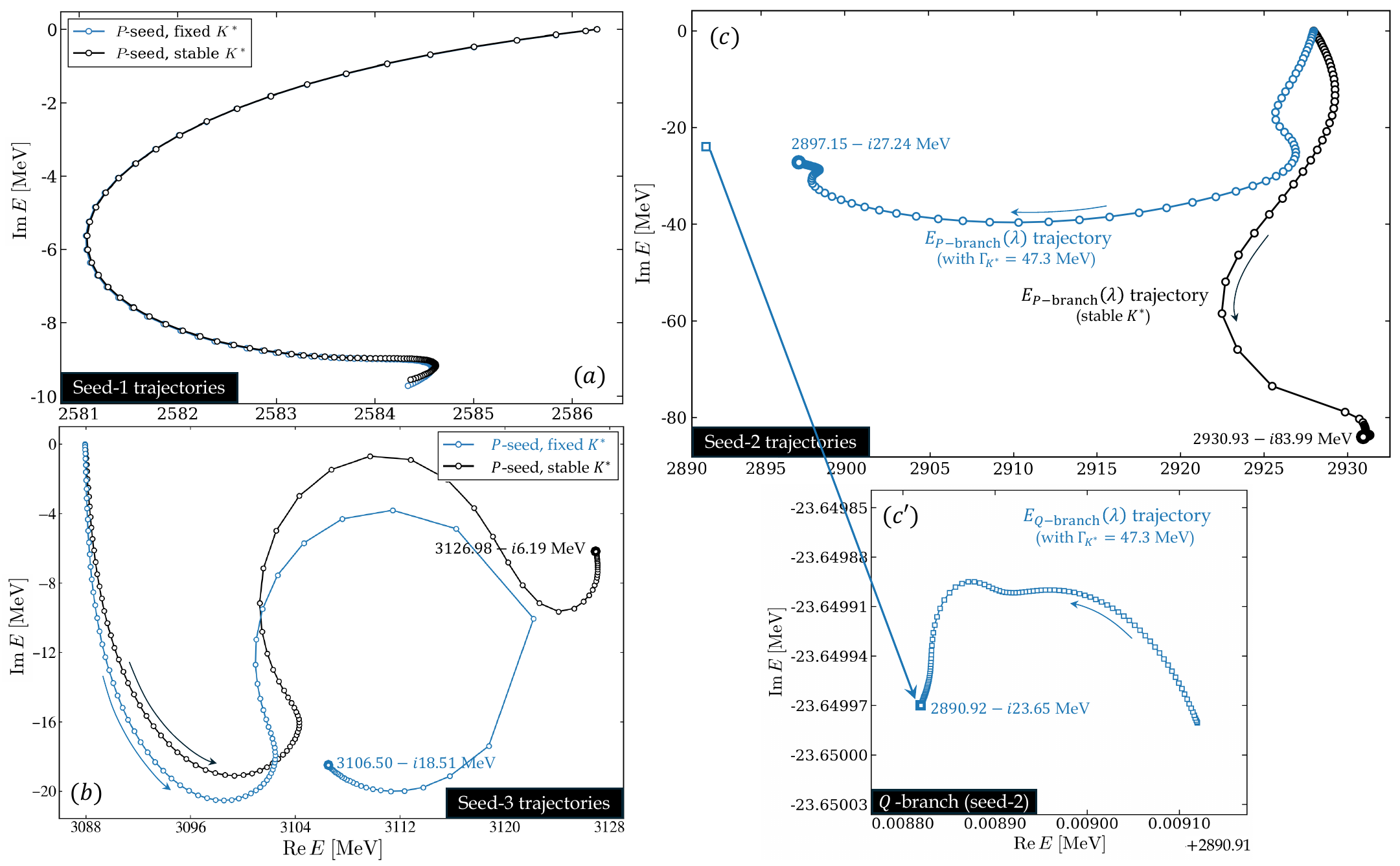}
\caption{Pole trajectories in 2BD as the auxiliary parameter $\lambda$ increases from $0$ to $1$.
Panels (a), (b), and (c) show the $P$ branches connected to bare compact seeds for $n=1$, $3$, and $2$, respectively, for $\Gamma_{K^*}=47.3~\mathrm{MeV}$ (blue) and a stable $K^*$ (black).
Markers indicate the sampled values of $\lambda$, arrows indicate increasing $\lambda$, and the endpoint labels give the poles at $\lambda=1$.
Panel (c$'$) enlarges the $Q$ branch in the seed~$2$ energy region, showing its weak displacement from the corresponding discretized $D^*K^*$ continuum eigenmode.
}
\label{fig:seed1_2BD}
\end{figure*}

A $P$ branch approaches a bare compact mass $M_n^{(0)}$ as $\lambda\to0$.
Figure~\ref{fig:seed1_2BD} shows the 2BD $P$-branch trajectories for the three bare compact seeds.
Panel (a) shows that the $n=1$ pole is nearly insensitive to the $K^*$ width.
For $n=2$ in Fig.~\ref{fig:seed1_2BD}(c), the stable-$K^*$ calculation gives
\[
E_{\rm pole}=2930.93-i\,83.99~\mathrm{MeV},
\]
whereas the finite-width prescription gives
\[
E_{\rm pole}=2897.15-i\,27.24~\mathrm{MeV}.
\]
For $n=3$ in Fig.~\ref{fig:seed1_2BD}(b), the endpoint changes from
$3126.98-i\,6.19~\mathrm{MeV}$ to $3106.50-i\,18.51~\mathrm{MeV}$.
The finite $K^*$ width therefore changes the dressed pole positions substantially.

\subsubsection{$Q$-branch comparison}

For comparison, Fig.~\ref{fig:seed1_2BD}(c$'$) shows the $Q$ branch in the $n=2$ energy region on an enlarged scale.
A $Q$ branch approaches an eigenmode of the two-meson continuum Hamiltonian $H_{QQ}$ as $\lambda\to0$.
The displayed branch starts from a discretized $D^*K^*$ eigenmode near $2890.92-i\,23.65~\mathrm{MeV}$ and moves only weakly as $\lambda$ is increased.
This motion of a $Q$ branch follows directly from the effective Hamiltonian in the two-meson continuum space in Eq.~\eqref{eq:H_eff_QQ}.
Let the right and left bi-orthonormalized eigenvectors of \(H_{QQ}\) satisfy
\begin{equation}
H_{QQ}\chi_a^R
=
\epsilon_a\chi_a^R,
\qquad
\chi_a^{L\,T}H_{QQ}
=
\epsilon_a\chi_a^{L\,T}.
\label{eq:Q_left_right_eigenvectors}
\end{equation}
For a nondegenerate continuum mode and away from a bare compact degeneracy, perturbation theory gives
\begin{equation}
E_{Q,a}(\lambda )
=
\epsilon_a
+
\lambda ^2
\sum_n
\frac{
v_{an}(\epsilon_a)
v_{na}(\epsilon_a)
}{
\epsilon_a-M_n^{(0)}
}
+
\mathcal O(\lambda ^4),
\label{eq:Q_branch_second_order_shift}
\end{equation}
where $v_{an}(E) \equiv\left[ \chi_a^{L\,T} \mathcal W^{QP}(E) \right]_n$ and $v_{na}(E)\equiv\left[ \mathcal W^{PQ}(E) \chi_a^R \right]_n$.
Equation~\eqref{eq:Q_branch_second_order_shift} shows that the leading displacement of a $Q$ branch is second order in \(\lambda \) and is suppressed by both the compact--continuum transition vertices and the detunings \(\epsilon_a-M_n^{(0)}\).
An individual discretized scattering mode therefore remains close to its uncoupled eigenvalue when its coupling to the localized bare compact seeds is weak and no near-degeneracy is present.
A genuine bound or resonant pole generated within \(H_{QQ}\) need not exhibit such a short trajectory.

% REVISION-BEGIN: cutoff subsection moved before width scan
\subsection{Dependence on the pion-exchange cutoff}
\label{subsec:cutoff_dependence}

\begin{figure*}[t]
\centering
\includegraphics[width=\textwidth]{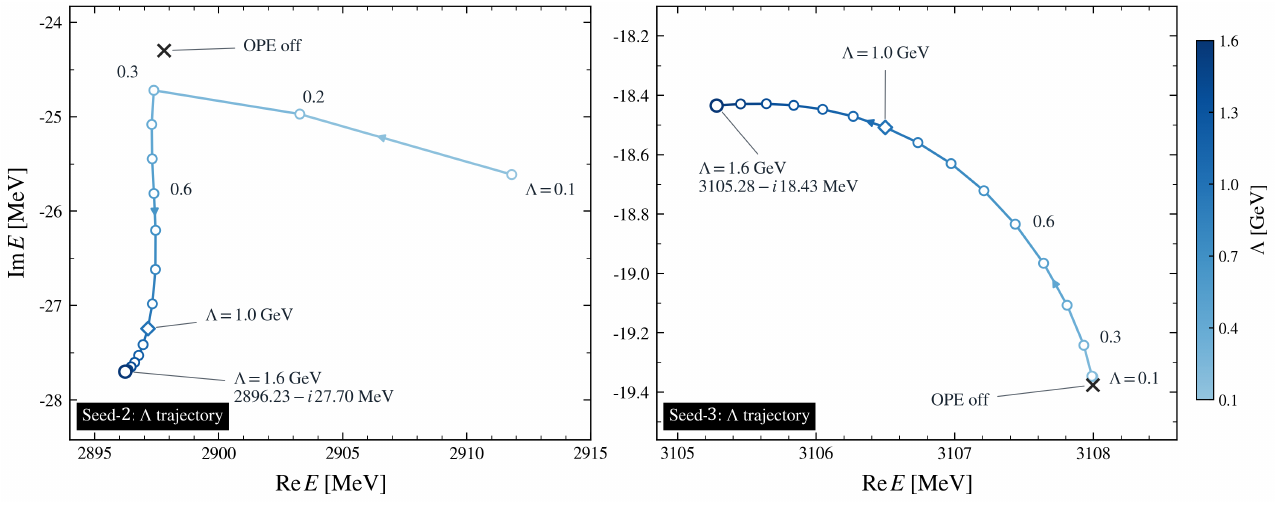}
\caption{
Cutoff dependence of the 2BD seed~$2$ (left) and seed~$3$ (right) pole positions at $\lambda=1$ and $\Gamma_{K^*}=47.3~\mathrm{MeV}$.
Open circles mark sampled cutoff values, the color scale gives $\Lambda$, and arrows indicate increasing $\Lambda$.
The points at $\Lambda=0.1$ and $0.2~\mathrm{GeV}$ are shown only to display the formal low-$\Lambda$ trend and are not interpreted as physical regulator choices, since the normalized form factor in Eq.~\eqref{eq:OPE_form_factor} vanishes at $\Lambda=m_\pi$.
Open diamonds mark the reference value $\Lambda=1.0~\mathrm{GeV}$, and the endpoint labels give the pole positions at $\Lambda=1.6~\mathrm{GeV}$.
The crosses labeled ``OPE off'' are separate reference calculations with $V_{QQ}^{\pi,\mathrm{long}}=0$ and the compact--continuum coupling kept at $\lambda=1$.
They do not correspond to a limiting value of $\Lambda$.
}
\label{fig:2BD_cutoff_dependence}
\end{figure*}

We next examine the sensitivity of the 2BD poles to the cutoff $\Lambda$ in Eq.~\eqref{eq:OPE_form_factor}.
Figure~\ref{fig:2BD_cutoff_dependence} shows the seed~$2$ and seed~$3$ pole positions for $0.1\leq\Lambda\leq1.6~\mathrm{GeV}$ at fixed $\lambda=1$ and $\Gamma_{K^*}=47.3~\mathrm{MeV}$.
The points at $\Lambda=0.1$ and $0.2~\mathrm{GeV}$ lie below or close to the pion-mass scale, where the normalized monopole form factor strongly suppresses the interaction and vanishes identically at $\Lambda=m_\pi$.
These two points display the formal low-cutoff continuation; the regulator comparison is made away from this pion-mass region.
The bare compact Hamiltonian, meson thresholds, and microscopic compact--continuum transition vertices are held fixed, and only the cutoff of the explicit pion interaction is varied.
Thus, unlike the coupling trajectories in Fig.~\ref{fig:seed1_2BD}, the curves describe the response of the fully coupled poles to this regulator variation.

For cutoff values away from the pion-mass scale, both trajectories become progressively less sensitive to further increases of $\Lambda$.
In particular, above the reference value $\Lambda=1.0~\mathrm{GeV}$ the pole positions change only weakly.
At $\Lambda=1.6~\mathrm{GeV}$, the pole positions are
\begin{align}
E_{\rm pole}^{\rm 2BD}(2)
&=
2896.23-i\,27.70~\mathrm{MeV},
\nonumber\\
E_{\rm pole}^{\rm 2BD}(3)
&=
3105.28-i\,18.43~\mathrm{MeV}.
\label{eq:2BD_cutoff_endpoints}
\end{align}
Relative to the $\Lambda=1.0~\mathrm{GeV}$ results, these correspond to shifts of $\Delta E_{\rm pole}=-0.92-i\,0.46~\mathrm{MeV}$ and $-1.22+i\,0.08~\mathrm{MeV}$ for seed~$2$ and seed~$3$, respectively.
For this upward variation of $\Lambda$, the changes in both the real and imaginary parts are much smaller than those caused by introducing the finite $K^*$ width.
The poles are therefore stable against the upward cutoff variation from $\Lambda=1.0$ to $1.6~\mathrm{GeV}$.

The ``OPE off'' reference points in Fig.~\ref{fig:2BD_cutoff_dependence} are obtained by setting $V_{QQ}^{\pi,\mathrm{long}}=0$ at $\lambda=1$, with the quark Hamiltonian, meson thresholds, and compact--continuum transition vertices fixed.
In this limit, the only interaction left in the two-meson space is the energy-dependent interaction $\lambda^2\mathcal W^{QP}G_P^{(0)}\mathcal W^{PQ}$ induced by the compact sector in Eq.~\eqref{eq:H_eff_QQ}, because the contactlike part of OPE has been removed and $H_{QQ}^{(0)}$ alone generates no pole.
The proximity of these points to the full results therefore shows that, in this 2BD calculation, the compact sector alone is sufficient to produce the seed~$2$ and seed~$3$ poles, while the explicit pion interaction gives only modest shifts.

\subsection{Dependence on the \(K^*\) width}
\label{subsec:Kstar_width_dependence}

\begin{figure*}[t]
\centering
\includegraphics[width=\textwidth]{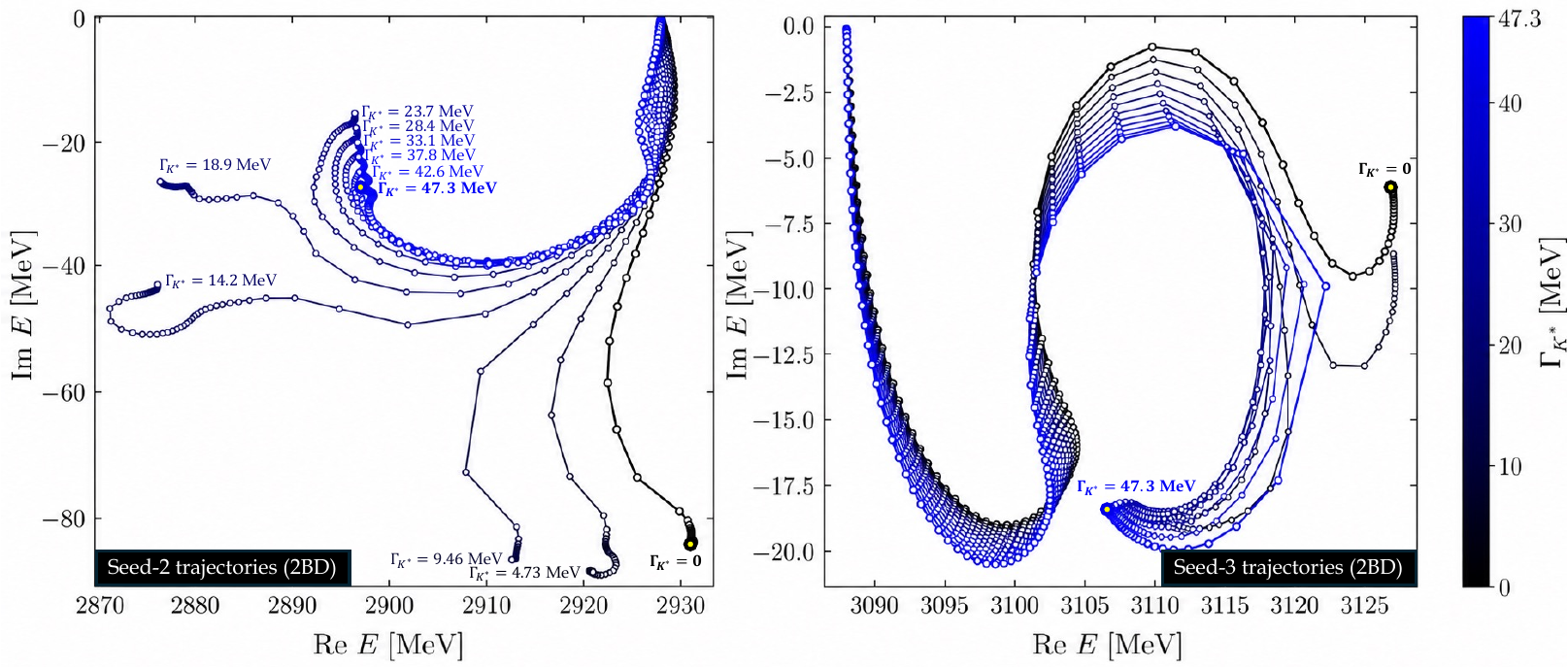}
\caption{
Dependence of the 2BD seed~$2$ (left) and seed~$3$ (right) $P$-branch trajectories on the input \(K^*\) width.
For each value of \(\Gamma_{K^*}\), the trajectory is followed by increasing \(\lambda \) from \(0\) to \(1\).
The curves interpolate continuously between the stable-\(K^*\) limit and \(\Gamma_{K^*}=47.3~\mathrm{MeV}\).
The seed~$1$ trajectory is omitted because it is nearly independent of \(\Gamma_{K^*}\).
}
\label{fig:Gamma_width_dependence}
\end{figure*}

Figure~\ref{fig:Gamma_width_dependence} displays the continuous deformation of the 2BD seed~$2$ and seed~$3$ trajectories as the input \(K^*\) width is varied from the stable limit to its physical value.
For each width, the trajectory is followed by increasing \(\lambda \) from \(0\) to \(1\).

The seed~$2$ trajectory changes most rapidly for intermediate widths of order \(10\)--\(25~\mathrm{MeV}\) and then evolves toward the finite-width endpoint.
The seed~$3$ trajectory retains its looplike structure and moves toward a larger magnitude of the negative imaginary part as $\Gamma_{K^*}$ increases.
The continuous deformation demonstrates that the finite-width poles are smoothly connected to the stable-\(K^*\) solutions, even though the final pole positions can change substantially.

The finite $K^*$ width changes the energy dependence of the continuum dressing rather than simply adding to the pole width.
A real-axis spectral-overlap diagnostic is introduced for the TGE seed~$3$ branch in Sec.~\ref{subsec:TGE_spectral_alignment}.
It compares local spectral sampling with sampling over the constituent-width scale, while the pole displacement is determined by the full analytically continued coupled-channel equation.

\subsection{Pole-residue structure}
\label{subsec:model_and_residue_results}

\begin{figure*}[t]
\centering
\includegraphics[width=0.90\textwidth]{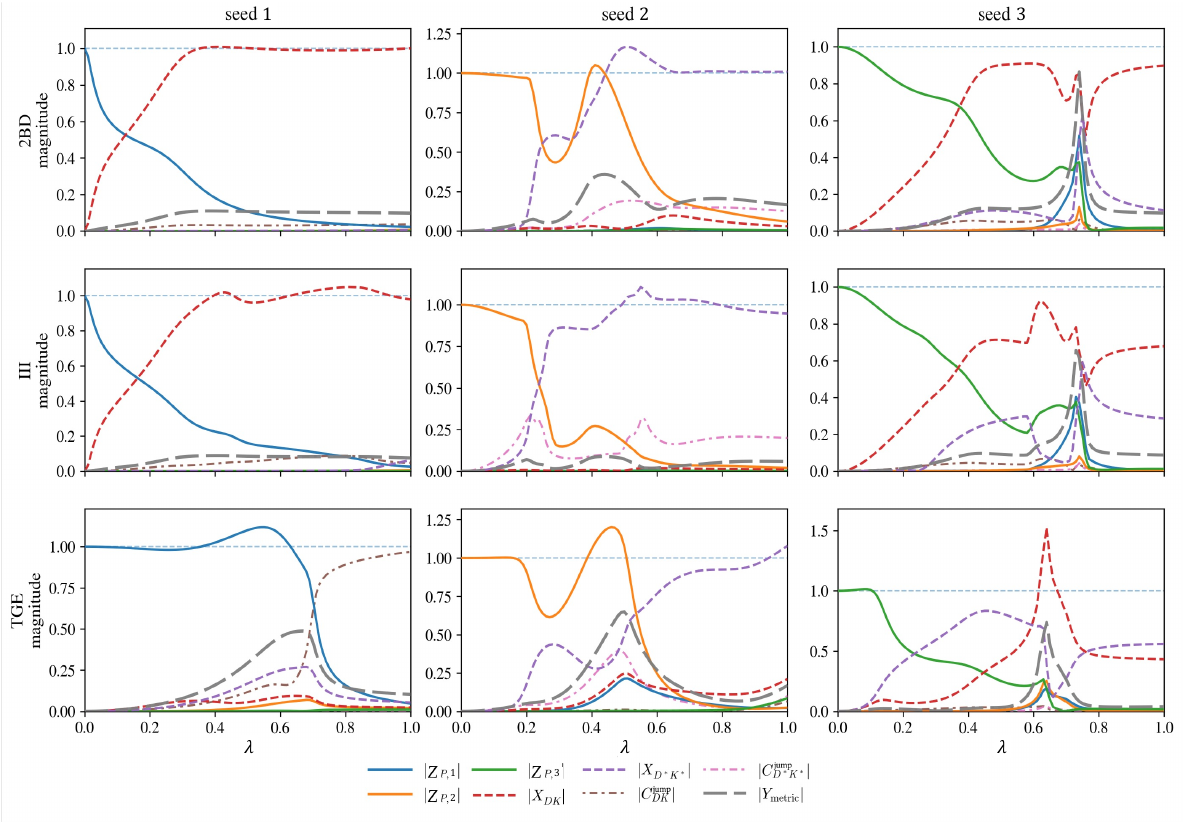}
\caption{
Absolute values of the pole residues along the finite-$K^*$ $P$-branch trajectories.
Columns correspond to bare compact seeds~$1$, $2$, and $3$, and rows to 2BD, III, and TGE.
The horizontal axis is the auxiliary parameter $\lambda$.
The contributions are the bare compact terms $|Z_{P,i}|$ ($i=1,2,3$), two-meson continuum propagation $|X_\alpha|$, sheet continuation $|C_\alpha^{\rm jump}|$, and the overlap term $|Y_{\rm metric}|$, with $\alpha=DK,D^*K^*$.
The complex contributions obey Eq.~\eqref{eq:residue_sum_rule}; the plotted magnitudes display their relative sizes.
}
\label{fig:residue}
\end{figure*}

The pole trajectories identify the bare compact seeds from which the $P$ branches develop.
The residue decomposition in Eq.~\eqref{eq:decomposition} then resolves their bare compact and two-meson continuum contributions at finite coupling.
Figure~\ref{fig:residue} displays this decomposition along the finite-$K^*$ $P$-branch trajectories.

\begin{table*}[t]
\caption{
Summary of the $P$-branch pole results for \((I,J^P)=(0,0^+)\) \(\bar u\bar d c s\).
The pole positions are evaluated at \(\lambda=1\) with the finite-\(K^*\) prescription.
The bare masses and pole positions are in MeV.
The column \(Z_P=\sum_i Z_{P,i}\) gives the total compact residue, and \(X_\alpha^{\rm tot}=X_\alpha+C_\alpha^{\rm jump}\) is the channel compositeness of Eq.~\eqref{eq:channel_compositeness}.
For \(n=1\) the pole lies below the \(D^*K^*\) threshold, so that \(X_{D^*K^*}^{\rm tot}=X_{D^*K^*}\).
The entries satisfy \(Z_P+X_{DK}^{\rm tot}+X_{D^*K^*}^{\rm tot}+Y_{\rm metric}=1\) within rounding.
}
\label{tab:pole_summary_all_seeds}
\scriptsize
\setlength{\tabcolsep}{4pt}
\begin{tabular}{cccccccc}
\hline\hline
$n$ & Model & \(M_n^{(0)}\) & \(E_{\rm pole}\) & \(Z_P\) & \(X_{DK}^{\rm tot}\) & \(X_{D^*K^*}^{\rm tot}\) & \(Y_{\rm metric}\) \\
\hline
$1$ & 2BD & \(2586.25\) & \(2584.33-i\,9.72\) & \(-0.012+i\,0.020\) & \(0.972-i\,0.111\) & \(0.007+i\,0.000\) & \(0.033+i\,0.092\) \\
$2$ & 2BD & \(2927.97\) & \(2897.15-i\,27.24\) & \(0.008-i\,0.060\) & \(0.024+i\,0.017\) & \(1.134+i\,0.037\) & \(-0.166+i\,0.006\) \\
$3$ & 2BD & \(3087.92\) & \(3106.50-i\,18.51\) & \(-0.011+i\,0.020\) & \(0.885+i\,0.022\) & \(0.048-i\,0.100\) & \(0.079+i\,0.058\) \\
\hline
$1$ & III & \(2555.73\) & \(2573.27-i\,22.87\) & \(-0.013+i\,0.024\) & \(0.934-i\,0.118\) & \(0.060+i\,0.022\) & \(0.019+i\,0.073\) \\
$2$ & III & \(2911.51\) & \(2905.77-i\,24.77\) & \(0.009-i\,0.018\) & \(0.005+i\,0.009\) & \(1.040+i\,0.032\) & \(-0.054-i\,0.023\) \\
$3$ & III & \(3082.80\) & \(3140.04-i\,29.76\) & \(-0.012+i\,0.017\) & \(0.670+i\,0.008\) & \(0.274-i\,0.079\) & \(0.068+i\,0.056\) \\
\hline
$1$ & TGE & \(2666.40\) & \(2638.47-i\,129.25\) & \(0.066-i\,0.012\) & \(0.979-i\,0.010\) & \(0.038-i\,0.039\) & \(-0.083+i\,0.061\) \\
$2$ & TGE & \(2955.67\) & \(2928.76-i\,29.98\) & \(-0.096+i\,0.022\) & \(-0.127-i\,0.027\) & \(1.103-i\,0.102\) & \(0.120+i\,0.106\) \\
$3$ & TGE & \(3171.45\) & \(3224.74-i\,122.26\) & \(-0.001+i\,0.013\) & \(0.413+i\,0.102\) & \(0.549-i\,0.108\) & \(0.039-i\,0.006\) \\\hline\hline
\end{tabular}

\end{table*}

For seed~$2$, the $D^*K^*$ channel compositeness of Eq.~\eqref{eq:channel_compositeness} is the dominant contribution in all three Hamiltonians.
Table~\ref{tab:pole_summary_all_seeds} gives $X_{D^*K^*}^{\rm tot}=1.134+i\,0.037$, $1.040+i\,0.032$, and $1.103-i\,0.102$ in 2BD, III, and TGE, respectively, while the total compact residues have magnitudes of approximately $0.061$, $0.020$, and $0.098$.
With $Z_P$ and $Y_{\rm metric}$ grouped as in Sec.~\ref{subsec:residue_decomposition}, we obtain $\tilde X_{D^*K^*}=0.85$, $0.94$, and $0.81$, with $U=0.33$, $0.11$, and $0.37$.
The seed~$2$ poles are therefore $D^*K^*$-molecular dominant in all three models.
This reading is cleanest in III, whereas the larger $U$ in 2BD and TGE indicates a larger ambiguity of the probabilistic interpretation.
This result is obtained with the finite $K^*$ width.
With a stable $K^*$, the 2BD and TGE seed~$2$ poles lie at $2930.93-i\,83.99$ and $2979.10-i\,59.52~\mathrm{MeV}$, much farther from the threshold.
Since near-threshold $s$-wave resonances are not composite dominant in general~\cite{Hyodo2013Threshold,KinugawaHyodo2024}, the $D^*K^*$ dominance found here is a dynamical outcome of the present coupled-channel model rather than a kinematical necessity.

At the same time, each tracked pole returns to seed~$2$ as $\lambda\to0$, and its real part moves from the bare mass toward the threshold.
The distance from the respective $D^*K^*$ threshold decreases from $39.9$, $10.7$, and $52.0~\mathrm{MeV}$ at $\lambda=0$ to $9.1$, $5.0$, and $25.1~\mathrm{MeV}$ at $\lambda=1$ in 2BD, III, and TGE.
The attraction of a bare state toward an $S$-wave threshold by the cusp of the dispersive self-energy is well known~\cite{Bugg2008Synchronise,LiMengChao2009,DanilkinSimonov2010}.
In other coupled-channel models, a near-threshold pole can instead be a dynamically generated companion of the bare state~\cite{vanBeverenRupp2003,Kalashnikova2005,CoitoRuppvanBeveren2013,GiacosaEtAl2019}; in the present calculation, the $\lambda$ trajectories identify the seed~$2$ poles with the shifted bare poles.
Once the pole lies close to the threshold, Eq.~\eqref{eq:ZP_bare_mass_derivative} shows that it is insensitive to the bare masses: a common shift of the bare masses moves the pole by only $|Z_P|\lesssim0.1$ times the shift.
The ordering of $|Z_P|$, III $<$ 2BD $<$ TGE, follows that of the pole distance from the complex $D^*K^*$ threshold, $5.1$, $9.7$, and $25.9~\mathrm{MeV}$.

The seed~$2$ poles are thus $D^*K^*$-molecular dominant in composition, whereas their formation relies on the short-range interaction generated by the compact seeds, as shown by the trajectories and by the ``OPE off'' calculation in Sec.~\ref{subsec:cutoff_dependence}.
The resulting poles provide a concrete realization of compact--continuum interplay with short-distance input fixed by ordinary-hadron data.

The lower and higher branches show a different pattern.
All seed~$1$ poles are $DK$-molecular dominant, with $X_{DK}^{\rm tot}=0.972-i\,0.111$, $0.934-i\,0.118$, and $0.979-i\,0.010$ in 2BD, III, and TGE ($U\le0.10$).
The TGE seed~$3$ pole receives comparable $DK$ and $D^*K^*$ contributions, $X_{DK}^{\rm tot}=0.413+i\,0.102$ and $X_{D^*K^*}^{\rm tot}=0.549-i\,0.108$.

\subsection{Pole trajectories in III}
\label{subsec:discussion_III}

In Fig.~\ref{fig:main_plot}, the finite-width III seed~$2$ trajectory initially lies to the right of the stable-$K^*$ trajectory, opposite to the 2BD case.
For the branch connected to bare compact seed~$2$, the small-\(\lambda \) expansion is
\begin{equation}
E_2(\lambda ) \simeq M_2^{(0)} + \lambda ^2 \Sigma_{22}\!\big(M_2^{(0)}\big) + \mathcal O(\lambda ^4), \label{eq:III_small_g0}
\end{equation}
where
\begin{equation}
\Sigma_{22}(E) = \mathcal W_{2Q}^{PQ}(E) \frac{1}{E-H_{QQ}} \mathcal W_{Q2}^{QP}(E). \label{eq:III_self_energy_11}
\end{equation}
The initial direction of the trajectory is therefore governed by the complex self-energy evaluated at the bare compact mass.

If the \(D^*K^*\) contribution is isolated and the energy dependence of the vertices is suppressed for this estimate, the real part of the finite-width correction takes the schematic form
\begin{align}
&\operatorname{Re} \left[ \Sigma_{22}^{\rm fixed} - \Sigma_{22}^{\rm stable} \right]
\nonumber\\&\simeq-\int_0^\infty \frac{p^2dp}{2\pi^2(\hbar c)^3} \mathcal V_2(p) \frac{ (\Gamma_{K^*}/2)^2 }{ x(p) \left[ x^2(p)+(\Gamma_{K^*}/2)^2 \right] }, \label{eq:III_fixed_stable_difference}
\end{align}
with $x(p)=
M_2^{(0)} - M_{D^*K^*}- {p^2}/{2\mu_{D^*K^*}}$ and
\begin{equation}
\mathcal V_2(p)
= \mathcal W_{2,D^*K^*}^{PQ} \big( M_2^{(0)};p \big)\,\mathcal W_{D^*K^*,2}^{QP} \big(M_2^{(0)};p \big).
\end{equation}
The sign of Eq.~\eqref{eq:III_fixed_stable_difference} is not fixed because \(x(p)\) changes sign at the on-shell momentum.
In III, the bare compact seed~$2$ mass \(M_2^{(0)}=2911.51~\mathrm{MeV}\) lies especially close to the fitted \(D^*K^*\) threshold, so the on-shell momentum is small and the above-on-shell part of the principal-value integral can compete strongly with the below-on-shell part.
This explains why the finite-width seed~$2$ trajectory can initially lie to the right of the stable-\(K^*\) trajectory, unlike the 2BD case with a larger detuning.

For seed~$3$, the real part of the endpoint changes only slightly, while the imaginary part changes from $-6.30$ to $-29.76~\mathrm{MeV}$.
The short interval near \(\lambda \simeq0.59\)--\(0.60\) is sensitive to the momentum discretization because the trajectory passes close to an eigenvalue of the discretized two-meson continuum Hamiltonian.
The endpoint in Table~\ref{tab:pole_summary_all_seeds} is obtained by continuing through this interval and checking the stability of the final pole under changes of the momentum grid.

\subsection{TGE trajectories and finite-width response}
\label{subsec:TGE_spectral_alignment}

The TGE trajectories show the strongest sensitivity to the finite \(K^*\) width.
For seed~$2$, the stable-\(K^*\) branch reaches $2979.10-i\,59.52~\mathrm{MeV}$, whereas the finite-width branch bends toward the lower-left region and ends at $2928.76-i\,29.98~\mathrm{MeV}$.
The approximately \(50~\mathrm{MeV}\) change in the real part shows that the unstable threshold reorganizes the dispersive dressing of the TGE seed rather than simply adding an absorptive contribution.
The residue remains dominated by \(X_{D^*K^*}\), so the endpoint is a \(D^*K^*\)-dominated pole connected adiabatically to a bare compact seed.

The seed~$3$ branch exhibits an even stronger finite-width effect.
At fixed $\lambda =1$, we have checked its continuous evolution as $\Gamma_{K^*}$ is increased from $0$ to $47.3~\mathrm{MeV}$.
Starting from the narrow stable-$K^*$ pole at $3226.86-i\,3.31~\mathrm{MeV}$, this continuation reaches the broad finite-width pole at $3224.74-i\,122.26~\mathrm{MeV}$.
The increase in $\Gamma_R$ from $6.62$ to $244.52~\mathrm{MeV}$ therefore occurs along the same pole branch within the present complex-threshold prescription.

To examine the associated real-axis energy dependence, we project the (unnormalized) continuum self-energy onto the left and right vectors of the seed~$3$ branch (continuum momentum integrals are suppressed),
\begin{equation}
\Sigma^{(3)}(E)
= \lambda ^2 \Psi_L^{(3)T} \mathcal W^{PQ}(E) G_Q(E) \mathcal W^{QP}(E) \Psi_R^{(3)}.
\label{eq:TGE_seed2_projected_self_energy}
\end{equation}
On the real axis, the corresponding spectral strength is
\begin{align}
&\rho^{(3)}(\omega)
=-\operatorname{Re}\Big(\frac{1}{2\pi i} \left[ \Sigma^{(3)}(\omega+i0) - \Sigma^{(3)}(\omega-i0) \right]\Big) \nonumber\\
&= \sum_{\pm}\mp\frac{1}{2\pi}\operatorname{Im} \big[ \lambda ^2 \Psi_L^{(3)T} \mathcal W^{PQ}G_Q\mathcal W^{QP} \Psi_R^{(3)} \big]\big|_{E=\omega\pm i0}. \label{eq:TGE_seed2_spectral_strength}
\end{align}
Here $G_Q(\omega\pm i0)=[\omega\pm i0-H_{QQ}^{\rm stable}]^{-1}$ is evaluated with a stable $K^*$.
To characterize the spectral strength sampled on the scale of the constituent width, we define the Lorentzian-weighted diagnostic
\begin{align}
\mathcal I^{(3)}_{\Gamma_{K^*}}(M_R)
\equiv
\int d\omega\,
\rho^{(3)}(\omega)L_{K^*}(\omega;M_R),
\label{eq:TGE_seed2_convolution}
\end{align}
where $M_R=\operatorname{Re}E_{\rm pole}$ and
\begin{equation}
L_{K^*}(\omega;M_R)
=
\frac{\Gamma_{K^*}/2}
{(M_R-\omega)^2+(\Gamma_{K^*}/2)^2}.
\end{equation}
The Lorentzian redistributes the weight over neighboring energies while preserving its total integral.
The net weighted strength is determined by the signed spectral integral.

In the full calculation, the constituent width is inserted only in the $D^*K^*$ channel, while channel mixing and the energy dependence of the transition vertices are included.
Equation~\eqref{eq:TGE_seed2_convolution} characterizes the real-axis spectral overlap, while the complex pole equation determines the mass and width.

\begin{figure}[t]
\centering
\includegraphics[width=\columnwidth]{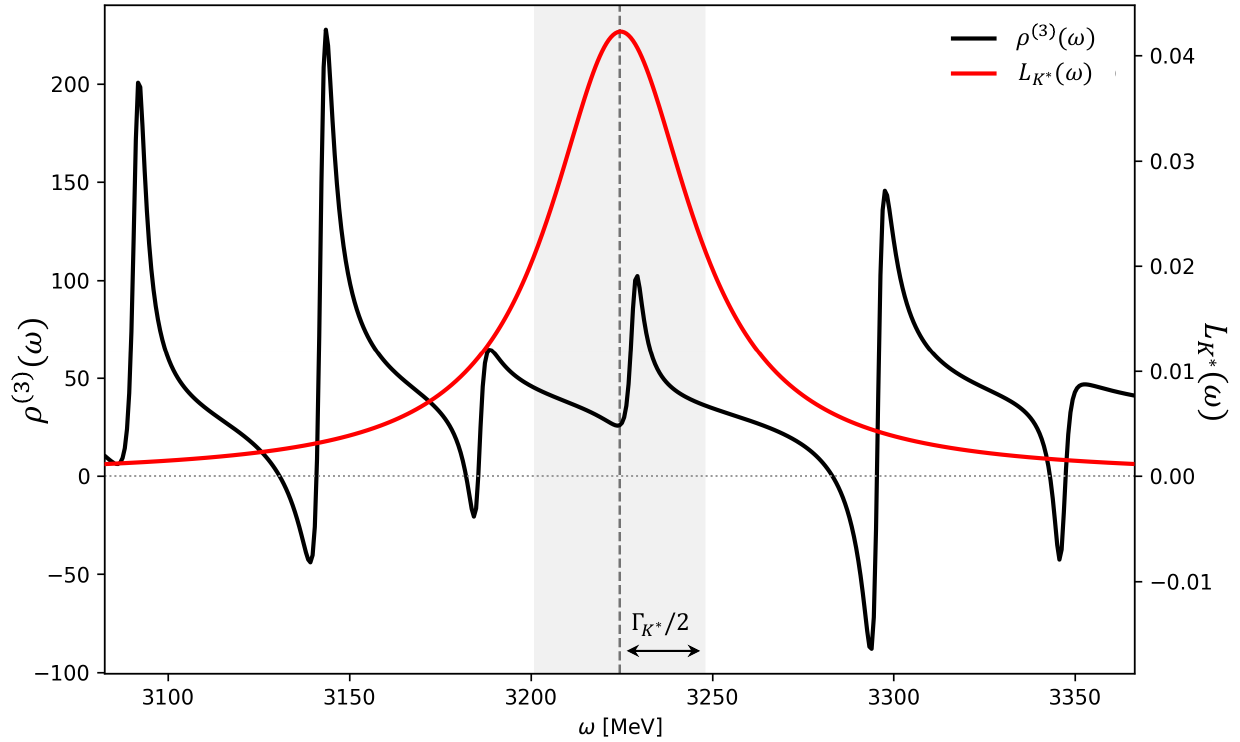}
\caption{
Real-axis spectral-overlap diagnostic for the TGE seed~$3$ branch.
The black curve shows the signed projected spectral strength $\rho^{(3)}(\omega)$, and the red curve shows the Lorentzian weight $L_{K^*}(\omega;M_R)$.
The vertical dashed line marks $\operatorname{Re}E_{\rm pole}$, and the shaded interval denotes $\operatorname{Re}E_{\rm pole}\pm\Gamma_{K^*}/2$.
The Lorentzian displays the constituent-width scale used in the spectral-overlap diagnostic.
}
\label{fig:tge_seed2_spectral_density}
\end{figure}

Figure~\ref{fig:tge_seed2_spectral_density} juxtaposes the numerical representation of the signed projected spectral strength and the Lorentzian weight.
In this diagnostic, $L_{K^*}(\omega;M_R)\to\pi\delta(\omega-M_R)$ as $\Gamma_{K^*}\to0$, whereas a finite width assigns weight to neighboring energies.
Because $\rho^{(3)}(\omega)$ can have either sign, both positive and negative regions contribute to $\mathcal I^{(3)}_{\Gamma_{K^*}}$.

\subsection{Model-dependent widths of the seed~$\textbf{1}$ and seed~$\textbf{3}$ poles}

The seed~$1$ and seed~$3$ poles distinguish TGE sharply from 2BD and III.
Their finite-width pole widths are approximately $258.5$ and $244.5~\mathrm{MeV}$, respectively, compared with widths of only a few tens of MeV in the other two models.

The residue decomposition in Table~\ref{tab:pole_summary_all_seeds} shows that the $DK$ compositeness of the broad TGE seed~$1$ pole, $X_{DK}^{\rm tot}=0.979-i\,0.010$, is essentially the same as that of its 2BD counterpart, $0.972-i\,0.111$.
Both poles are therefore $DK$-molecular dominant.
The two models differ only in how this compositeness is distributed between the reference-sheet and sheet-continuation terms.
At \(\lambda =1\),
\begin{align}
X_{DK}^{\rm 2BD} &= 0.997-i\,0.084, & C_{DK}^{\rm jump,2BD} &= -0.025-i\,0.027,\nonumber\\
X_{DK}^{\rm TGE} &= 0.010-i\,0.022, & C_{DK}^{\rm jump,TGE} &= 0.969+i\,0.012.\nonumber
\end{align}
Because this split depends on the reference contour (Sec.~\ref{subsec:residue_decomposition}), it does not represent a difference in composition.
It reflects how far the pole lies on the unphysical sheet relative to the momentum scale of the transition vertices.
For the TGE pole, the on-shell momentum is $k_{DK}\simeq477-i\,106~\mathrm{MeV}$, so the outgoing $DK$ wave grows over a length $1/|\operatorname{Im}k_{DK}|\simeq1.9~\mathrm{fm}$, comparable to the hadronic scale, and the normalization is carried by the continued on-shell vertex.
For the 2BD pole, $k_{DK}\simeq417-i\,9~\mathrm{MeV}$, and the corresponding length is about $22~\mathrm{fm}$.
A large width alone does not determine the split: the TGE seed~$3$ pole has a comparable $\operatorname{Im}k_{D^*K^*}$ but a negligible continuation term, because its on-shell momenta lie where the vertices are suppressed.

The difference develops before the endpoints are reached.
Near $\lambda =0.6$, the TGE seed~$1$ width has already grown to about $145~\mathrm{MeV}$, while the 2BD width has nearly saturated at about $18~\mathrm{MeV}$.
For a simple pole on a fixed Riemann sheet, differentiating the nonlinear pole equation with respect to $\lambda ^2$ gives
\begin{equation}
\frac{dE_{\rm pole}}{d(\lambda ^2)}
=
\frac{\Psi_L^T\Sigma(E_{\rm pole})\Psi_R}{\mathcal N}.
\label{eq:pole_coupling_derivative}
\end{equation}
The local coupling response depends on both the projected self-energy in the numerator and its energy dependence through $\mathcal N=\Psi_L^TD'(E_{\rm pole})\Psi_R$.
Their ratio is invariant under rescaling the left and right pole vectors, whereas the magnitude of $\mathcal N$ alone does not determine the response.
Toward $\lambda =1$, the $DK$ part of the TGE seed~$1$ normalization is increasingly carried by the sheet-continuation term, consistent with the growth of its width.

The broadening reflects the full TGE Hamiltonian, including the refitted two-body background.
In a test calculation with the explicit TGE term switched off (limit of $A=B=C=0$), the seed~$1$ pole remains very broad at $\lambda =1$:
\begin{align}
E_{\rm pole}^{\rm stable}(1)
&= 2587.251-i\,114.070~\mathrm{MeV},
\nonumber\\
E_{\rm pole}^{\rm fixed}(1)
&= 2585.961-i\,114.689~\mathrm{MeV}.\nonumber
\end{align}
Thus switching off the explicit three-body term in this test does not recover the narrow seed~$1$ pole of the independently fitted 2BD Hamiltonian.
The contrast must therefore be discussed in the context of the complete fitted Hamiltonians, rather than attributed to the explicit three-body matrix element alone.

The TGE Hamiltonian yields a distinctive hierarchy: seed~$2$ has a width of about $60~\mathrm{MeV}$, whereas seed~$1$ and seed~$3$ have widths of about $250~\mathrm{MeV}$.
The broad seed~$1$ pole is already present in the stable-$K^*$ calculation, while the large seed~$3$ width develops under the finite-width prescription.
These two poles thus probe different parts of the dressed dynamics.

The width pattern of the seed~$1$ and seed~$3$ poles provides a discriminating target for production-amplitude analyses, where the pole contributions enter together with production couplings and interference.
The short-distance interaction in Eq.~\eqref{eq:H_eff_QQ} is approximated here by three compact seeds.
A calculation with additional compact states could test this truncation by treating the quark interactions and OPE together using complex or real scaling.
It would also examine whether the broad seed~$1$ and seed~$3$ solutions remain isolated resonances or merge into the continuum.

\subsection{Additional finite-coupling solutions}
\label{subsec:discussion_additional_solutions}

Additional finite-coupling solutions are displayed separately in Fig.~\ref{fig:spurious} of Appendix~\ref{app:hidden_partial_waves}.
Their appearance may be related to the $P$-wave components automatically generated by Jacobi rearrangements of the Gaussian basis.
The appendix summarizes this possible connection and distinguishes these internal components from explicit $D_1K$ and $DK_1$ continuum channels.
The model comparison above uses the $P$-branch poles connected to the selected bare compact seeds.

\section[Summary and discussion]{Summary and discussion}
\label{sec:summary}

We have studied the $T_{cs0} (\bar u\bar d c s)$ system with $(I,J^P)=(0,0^+)$ by coupling the bare compact seed states ($P$ space) to the $DK$ and $D^*K^*$ scattering states ($Q$ space).
Three Hamiltonians, 2BD, III, and TGE, are used for the bare compact four-quark states.
The parameters of the 2BD, III, and TGE Hamiltonians are fixed by a common set of the ground-state hadron spectrum, respectively.
The resulting bare compact masses, meson thresholds, wave functions, and transition vertices are used in the pole calculation of the tetraquark $T_{cs0}$.

We consider the effects of the three-body force in the $P$ space arising from the instanton induced interaction among the light quarks, $\bar u$, $\bar d$ and $s$, in the III model, while the TGE model parametrizes the two-gluon exchanges among the quarks and antiquarks.
We also consider the finite width of $K^*$ in the $Q$ space.

The effects of the coupling between the $P$ and $Q$ spaces are visualized by changing an auxiliary parameter $\lambda$ from 0 (no coupling) to 1 (full coupling). We have found that three seed states, $n=1, 2$ and 3, are contributing to the scattering amplitudes in the relevant energy region. In the 2BD and III models, all 3 seed-states contribute to resonances at the full coupling, while in the TGE model, the widths of the seed 1 and seed 3 poles become large. We have also found that the effects of the $K^*$ width are larger for the seed 2 poles in the TGE and 2BD models, and also for the seed 3 pole in the TGE model.

Full coupled-channel calculation with the finite-width $K^*$ gives the seed~$2$ poles at $2897.15-i\,27.24$, $2905.77-i\,24.77$, and $2928.76-i\,29.98~\mathrm{MeV}$, respectively.
The III pole is closest to its model $D^*K^*$ threshold, while the TGE pole lies farthest above it.
For comparison with the 2025 BW central mass of $2883~\mathrm{MeV}$, the pole masses are higher by approximately $14$, $23$, and $46~\mathrm{MeV}$ in 2BD, III, and TGE, respectively.
Their $D^*K^*$ compositeness is close to unity, indicating that these dressed seed~$2$ poles are $D^*K^*$-molecular-dominant resonances.  We therefore identify them as candiates for the  $T_{cs0}(2870)$.
To  confirm this assignment, a detailed comparison of the production amplitudes and line shapes is needed.

\subsection{Comparison with other studies}

Table~\ref{tab:Tcs_literature_comparison} compares earlier scalar-state calculations and BW measurements with our seed~$2$ poles.
The table includes charge-conjugate configurations and gives the isospin and characteristic result for each study.
The distinct $T_{c\bar s}$ flavor sector is omitted.

\begin{table*}[t]
\caption{
Selected $J^P=0^+$ results discussed in connection with $T_{cs0}(2870)$, originally reported as $X_0(2900)$.
All masses and widths are in MeV.
The last column distinguishes spectrum estimates, calculated poles, and real-axis line-shape parameters; these are not interchangeable definitions of $M$ and $\Gamma$.
For the present work, $M=\operatorname{Re}E_{\rm pole}$ and $\Gamma=-2\operatorname{Im}E_{\rm pole}$ at $\lambda=1$, $\Lambda=1.0~\mathrm{GeV}$, and $\Gamma_{K^*}=47.3~\mathrm{MeV}$.
For Wang et al., the widths sum the quoted two-body contributions at their calculated compact masses.
The two additional isoscalar levels of Wang et al. are comparison states, not their $X_0(2900)$ assignment.
Mixed isospin denotes the charge-basis result of Ortega et al., with both $I=0$ and $I=1$ components.
Experimental uncertainties are statistical and systematic, respectively.
A dash denotes an unreported calculated width or an unspecified isospin.
}
\label{tab:Tcs_literature_comparison}
\footnotesize
\setlength{\tabcolsep}{3pt}
\renewcommand{\arraystretch}{1.25}
\begin{ruledtabular}
\begin{tabular}{p{0.20\textwidth}ccc p{0.34\textwidth}}
Study & $I$ & $M$ & $\Gamma$ & \raggedright Nature of the quoted result \tabularnewline
\hline
Karliner and Rosner~\cite{KarlinerRosner2020}
& $0$ & $2863\pm12$ & --
& \raggedright Compact string-junction mass estimate. \tabularnewline
H.-X. Chen et al.~\cite{ChenChenDongSu2020}
& -- & $2870^{+190}_{-140}$ & --
& \raggedright QCD sum rule with a $D^*K^*$-type current; isospin unresolved. \tabularnewline
G.-J. Wang et al.~\cite{WangMengXiaoOkaZhu2021}
& $1$ & $2941$ & $26.6$
& \raggedright Variational compact mass; sum of quark-interchange two-body decay widths. \tabularnewline
Molina and Oset~\cite{MolinaOset2020}
& $0$ & $2866$ & $57$
& \raggedright Molecular amplitude; the 2020 mass and width are calibration inputs. \tabularnewline
B. Wang and Zhu~\cite{WangZhu2022}
& $0$ & $2873.6^{+11.3}_{-13.5}$ & $72.1^{+10.5}_{-9.8}$
& \raggedright Coupled-channel pole with OPE and contact terms fitted to the event distribution. \tabularnewline
Ortega et al.~\cite{OrtegaEntemFernandezSegovia2023}
& mixed & $2901.9^{+0.5}_{-0.8}$ & $51^{+0}_{-1}$
& \raggedright Virtual pole; reported $I=1$ component $\simeq78\%$; quark-model inputs fixed previously. \tabularnewline
\hline
Present work: 2BD, seed 2
& $0$ & $2897.15$ & $54.48$
& \raggedright Dressed pole. \tabularnewline
Present work: III, seed 2
& $0$ & $2905.77$ & $49.54$
& \raggedright Dressed pole. \tabularnewline
Present work: TGE, seed 2
& $0$ & $2928.76$ & $59.96$
& \raggedright Dressed pole. \tabularnewline
\hline
\multicolumn{5}{l}{Additional isoscalar reference levels} \\
G.-J. Wang et al.~\cite{WangMengXiaoOkaZhu2021}
& $0$ & $2649$ & $48.1$
& \raggedright Variational compact mass and quark-interchange decay estimate. \tabularnewline
G.-J. Wang et al.~\cite{WangMengXiaoOkaZhu2021}
& $0$ & $3013$ & $104.4$
& \raggedright Variational compact mass and quark-interchange decay estimate. \tabularnewline
\hline
LHCb (2020)~\cite{LHCb2020Amplitude}
& -- & $2866\pm7\pm2$ & $57\pm12\pm4$
& \raggedright Experimental BW parameters. \tabularnewline
LHCb (2024)~\cite{LHCb2024DstarDK}
& -- & $2914\pm11\pm15$ & $128\pm22\pm23$
& \raggedright Experimental BW parameters. \tabularnewline
LHCb (2025)~\cite{LHCb2025Tcs0}
& -- & $2883\pm11\pm8$ & $87^{+22}_{-47}\pm17$
& \raggedright Experimental BW parameters. \tabularnewline
\end{tabular}
\end{ruledtabular}
\end{table*}

Wang et al.~\cite{WangMengXiaoOkaZhu2021} calculate compact tetraquark masses and wave functions using the variational method.
They then use the quark-interchange model to estimate two-meson decay widths from these wave functions.
They also suggest real scaling to check whether the finite-basis levels survive as resonances.
Their results give the compact spectrum together with decay estimates.

In our work, we couple the compact seeds to the $DK$ and $D^*K^*$ continua and solve the analytically continued pole equation~\eqref{eq:pole_equation}.
Following the poles from $\lambda=0$ to $1$ shows how their masses, widths, and residues change with continuum coupling.
The seed~$2$ poles remain near the $D^*K^*$ thresholds and have continuum-dominated residues.
The lower- and higher-mass TGE poles, by contrast, become broad.

Wang et al. propose an $I=1$ state for $X_0(2900)$, while we study the $I=0$ channel in this work.
Their two $I=0$ scalar states are also included in Table~\ref{tab:Tcs_literature_comparison}.
The lower state has a mass close to our TGE seed~$1$ pole, but its estimated width is much smaller.

Molina and Oset calibrate their molecular amplitude to the 2020 mass and width, while B. Wang and Zhu fit the event distribution using contact interactions and OPE~\cite{MolinaOset2020,WangZhu2022}.
Ortega et al. find a near-threshold virtual pole using previously fitted quark-model interactions and a complex-mass treatment of unstable mesons~\cite{OrtegaEntemFernandezSegovia2023}.

\subsection{Pole trajectories and continuum contributions}

The trajectories for $\lambda =0\to 1$ for all three Hamiltonians connect the bare compact seed to a $D^*K^*$-dominated complex pole. 
At the full coupling $\lambda=1$, the two-meson continuum contribution becomes dominant.
The trajectory gives a connection to one of the bare states, while the residue represents the contributions of the compact states as well as two-meson channels at the full coupling.
Eliminating the compact amplitudes produces the energy-dependent meson interaction in Eq.~\eqref{eq:H_eff_QQ}.
Through this interaction, the compact states still affect the two-meson dynamics even when the pole residue is continuum dominated~\cite{WangYangWuOkaZhu2024}.

\subsection{Finite-width effects and model-dependent pole widths}

Effects of the finite $K^*$ width are also studied.
The $K^*$ width changes both the dispersive and absorptive parts of the pole self-energy.
In the 2BD and TGE models, the seed~$2$ poles become narrower, while the TGE seed~$3$ pole becomes much broader.

The spectrum of the seed~$1$ and seed~$3$ poles has a stronger dependence on the short-distance Hamiltonian than the common seed~$2$ residue pattern.
TGE gives the smallest ordinary-hadron residuals and predicts seed~$1$ and seed~$3$ widths of about $250~\mathrm{MeV}$, alongside a seed~$2$ width of about $60~\mathrm{MeV}$.
The corresponding 2BD and III poles are substantially narrower.
This contrast reflects the complete Hamiltonians fixed by ordinary-hadron data and provides a target for production-amplitude analyses beyond the near-threshold pole mass.

The calculation combines three bare compact seeds, relative-$S$-wave $DK$ and $D^*K^*$ channels, the long-range pion potential, and an effective complex threshold for the unstable $K^*$.
Additional finite-coupling roots and their possible relation to Jacobi-generated partial waves are discussed separately in Appendix~\ref{app:hidden_partial_waves}.
An explicit $D^*K\pi$ or $DK^*\pi$ three-body continuum and a calculation of the production amplitudes would allow a closer comparison with experimental line shapes.
Our results concern the $I=0$ channel, and the isovector assignments in Table~\ref{tab:Tcs_literature_comparison} remain open.
The common near-threshold molecular dominance and the different widths of the seed~$1$ and seed~$3$ poles show how a molecular composition can coexist with sensitivity to the short-distance quark dynamics.

\section*{Acknowledgments}
This work was supported by the National Research Foundation of Korea (NRF) under Grant No. RS-2023-NR077232. A.P. acknowledges support from the NRF under Grant No. RS-2025-23963552.
M.O. acknowledges support from JSPS Grants-in-Aid for Transformative Research Areas (Quantum Matter Science in the Universe Opened Up by Precise Numerical Calculations), JP25A203 and JP25H01267, and also by JSPS Grants-in-Aid for Scientific Research JP23K03427.

\appendix

\section{Momentum space discretization}
\label{app:momentum_discretization}

This appendix summarizes the numerical representation of the continuum operators used in the pole equation.
The radial momentum integral is approximated by a quadrature rule,
\begin{equation}
\int_0^\infty \frac{p^2dp}{2\pi^2(\hbar c)^3} f(p) \simeq \sum_i w_i f(p_i),\quad w_i = \omega_i \frac{p_i^2}{2\pi^2(\hbar c)^3},
\label{eq:app_momentum_discretization}
\end{equation}
where \(p_i\) and \(\omega_i\) are the quadrature points and weights, respectively.
In the numerical calculations, each radial momentum integral is discretized with $N_p=48$ points over the interval $0\leq p\leq p_{\max}$, with $p_{\max}=2600~\mathrm{MeV}$.
The number of grid points and the upper momentum limit were increased until the $P$-branch pole trajectories and their physical endpoints became stable under further enlargement of the momentum grid.
The above values are used throughout the calculations for all three Hamiltonians and for both the stable- and finite-$K^*$ prescriptions.
Using the combined continuum index \(a=(\alpha,i)\), we introduce symmetrically weighted transition vertices,
\begin{align}
\mathsf W_{m,a}^{PQ}(E)
=
\sqrt{w_i}\,
\mathcal W_{m\alpha}^{PQ}(E;p_i),\nonumber\\
\mathsf W_{a,n}^{QP}(E)
=
\sqrt{w_i}\,
\mathcal W_{\alpha n}^{QP}(E;p_i).
\label{eq:app_weighted_vertex_QP}
\end{align}
The square-root weighting preserves the symmetric integral-operator structure in the discretized representation.
The two-meson continuum Hamiltonian becomes
\begin{equation}
\mathsf H_{Q,\alpha i,\beta j}
=
E_\alpha^{(0)}(p_i)
\delta_{\alpha\beta}\delta_{ij}
+
\sqrt{w_i}\,
V_{\alpha\beta}^{\pi,\mathrm{long}}(p_i,p_j)
\sqrt{w_j}.
\label{eq:app_discretized_HQ}
\end{equation}
The reference-sheet self-energy is then evaluated as
\begin{equation}
\Sigma_{mn}^{\rm ref}(E)
\simeq
\sum_{a,b}
\mathsf W_{m,a}^{PQ}(E)
\left[
E\mathbf 1_Q-\mathsf H_Q
\right]_{ab}^{-1}
\mathsf W_{b,n}^{QP}(E).
\label{eq:app_discretized_self_energy}
\end{equation}
In practice, the inverse matrix in Eq.~\eqref{eq:app_discretized_self_energy} is not constructed explicitly.
For each compact index \(n\), we solve
\begin{equation}
\sum_b \left[ E\delta_{ab} - \mathsf H_{Q,ab} \right] X_{bn}(E) = \mathsf W_{a,n}^{QP}(E),
\label{eq:app_continuum_linear_system}
\end{equation}
and form
\begin{equation}
\Sigma_{mn}^{\rm ref}(E) = \sum_a \mathsf W_{m,a}^{PQ}(E) X_{an}(E).
\label{eq:app_self_energy_linear_solve}
\end{equation}
This linear-system formulation avoids an explicit matrix inversion and is numerically more stable near continuum eigenvalues.

The eigenvalues of the two-meson continuum Hamiltonian displayed as $Q$-branch starting points are eigenvalues of the discretized matrix \(\mathsf H_Q\).
Individual continuum-grid eigenvalues may therefore vary as the quadrature grid is refined, whereas a genuine bound or resonance pole generated by the continuum interaction should remain stable under such refinements.

The dressed transition vertices entering the discontinuity term are obtained by discretizing Eq.~\eqref{eq:dressed_vertex_PQ} on the same momentum grid used for the continuum resolvent.
We define the diagonal free propagator matrix by
\begin{equation}
\big[
\mathsf G_Q^{(0)}(E)
\big]_{\alpha i,\beta j}
=
\frac{
\delta_{\alpha\beta}\delta_{ij}
}{
E-E_\alpha^{(0)}(p_i)
},
\label{eq:app_free_grid_propagator}
\end{equation}
and the symmetrically weighted pion potential by
\begin{equation}
\mathsf V_{\alpha i,\beta j}
=
\sqrt{w_i}\,
V_{\alpha\beta}^{\pi,\mathrm{long}}(p_i,p_j)
\sqrt{w_j}.
\label{eq:app_weighted_pion_potential}
\end{equation}
The weighted dressed vertices are defined as
\begin{align}
\mathsf\Gamma_{\alpha i,n}^{QP}(E)
&=
\sqrt{w_i}\,
\Gamma_{\alpha n}^{QP}(E;p_i),\nonumber\\
\mathsf\Gamma_{m,\alpha i}^{PQ}(E)
&=
\sqrt{w_i}\,
\Gamma_{m\alpha}^{PQ}(E;p_i).
\label{eq:app_weighted_Gamma_PQ}
\end{align}
The discretized \(QP\) vertex is obtained from the linear system
\begin{equation}
\big[
\mathbf 1_Q
-
\mathsf V
\mathsf G_Q^{(0)}(E)
\big]
\mathsf\Gamma^{QP}(E)
=
\mathsf W^{QP}(E).
\label{eq:app_dressed_vertex_QP_linear}
\end{equation}
Similarly, the \(PQ\) vertex satisfies
\begin{equation}
\mathsf\Gamma^{PQ}(E)
\big[
\mathbf 1_Q
-
\mathsf G_Q^{(0)}(E)
\mathsf V
\big]
=
\mathsf W^{PQ}(E).
\label{eq:app_dressed_vertex_PQ_linear}
\end{equation}
For numerical solution, the latter equation may equivalently be written as
\begin{equation}
\big[\mathbf 1_Q-(\mathsf G_Q^{(0)}(E)\mathsf V)^T\big]
\left[\mathsf\Gamma^{PQ}(E)\right]^T
=
\left[\mathsf W^{PQ}(E)\right]^T.
\label{eq:app_dressed_vertex_PQ_transposed}
\end{equation}
No complex conjugation is taken in Eq.~\eqref{eq:app_dressed_vertex_PQ_transposed}, because the two analytically continued vertices are treated as independent left and right quantities.

After the grid values have been obtained, the vertices at the complex on-shell momentum \(k_\alpha(E)\) are reconstructed directly from the integral equations.
For the \(QP\) vertex,
\begin{align}
&\Gamma_{\alpha n}^{QP}
\!\left(E;k_\alpha(E)\right)
=
\mathcal W_{\alpha n}^{QP}
\!\left(E;k_\alpha(E)\right)
\label{eq:app_onshell_Gamma_QP}\\
&\quad+
\sum_{\beta,j}
w_j\,
V_{\alpha\beta}^{\pi,\mathrm{long}}
\!\left(k_\alpha(E),p_j\right)
G_{\beta}^{(0)}(E;p_j)
\Gamma_{\beta n}^{QP}(E;p_j),\nonumber
\end{align}
where $G_{\beta}^{(0)}(E;p_j)=\big[E-E_\beta^{(0)}(p_j)\big]^{-1}$.
The corresponding \(PQ\) vertex is
\begin{align}
&\Gamma_{m\alpha}^{PQ}
\!\left(E;k_\alpha(E)\right)
=
\mathcal W_{m\alpha}^{PQ}
\!\left(E;k_\alpha(E)\right)
\label{eq:app_onshell_Gamma_PQ}\\
&\quad+
\sum_{\beta,j}
w_j\,
\Gamma_{m\beta}^{PQ}(E;p_j)
G_{\beta}^{(0)}(E;p_j)
V_{\beta\alpha}^{\pi,\mathrm{long}}
\!\left(p_j,k_\alpha(E)\right).\nonumber
\end{align}
The momentum \(k_\alpha(E)\) is evaluated on the Riemann-sheet branch specified in Eq.~\eqref{eq:sheet_momenta}.
Accordingly, the transition vertices and pion potentials appearing in Eqs.~\eqref{eq:app_onshell_Gamma_QP} and \eqref{eq:app_onshell_Gamma_PQ} are evaluated by analytic continuation to the same complex momentum.
These on-shell vertices are then inserted into Eq.~\eqref{eq:sheet_jump}.

\section{Color matrices}
For tetraquarks $\overline{q}(1)\overline{q}(2)q(3)q(4)$, there are three different color basis representations: $\{|\mathbf{3}_{12}\overline{\mathbf{3}}_{34}\rangle$, $|\overline{\mathbf{6}}_{12}\mathbf{6}_{34}\rangle\}$, $\{|\mathbf{1}_{13}\mathbf{1}_{24}\rangle$, $|\mathbf{8}_{13}\mathbf{8}_{24}\rangle\}$, and $\{|\mathbf{1}_{14}\mathbf{1}_{23}\rangle$, $|\mathbf{8}_{14}\mathbf{8}_{23}\rangle\}$. The two- and three-quark color matrices for antidiquark-diquark and singlet-octet representations are represented here. For $|\mathbf{3}_{12}\overline{\mathbf{3}}_{34}\rangle,\;|\overline{\mathbf{6}}_{12}\mathbf{6}_{34}\rangle$ color basis
\begin{align}
    &\bar\lambda_1^c\bar\lambda_2^c=\lambda_3^c\lambda_4^c=\begin{pmatrix}
        -8/3 & 0 \\ 0 & 4/3
    \end{pmatrix},
\end{align}
\vspace{-0.3cm}
\begin{align}
&\bar\lambda_1^c\lambda_3^c=\bar\lambda_2^c\lambda_4^c=\begin{pmatrix}
        -4/3 & -2\sqrt{2}\\ -2\sqrt{2}&-10/3
    \end{pmatrix},
\end{align}
\vspace{-0.3cm}
\begin{align}
    & \bar\lambda_1^c\lambda_4^c=\bar\lambda_2^c\lambda_3^c=\begin{pmatrix}
        -4/3 & 2\sqrt{2}\\ 2\sqrt{2}&-10/3
    \end{pmatrix},
\end{align}
\vspace{-0.3cm}
\begin{align}
    &f^{abc}\overline{\lambda}_1^a \overline{\lambda}_2^b \lambda_3^c = f^{abc}\overline{\lambda}_1^a \lambda_3^b \lambda_4^c = \left(
    \begin{tabular}{cc}
       $0$  & $-4i\sqrt{2}$ \\
       $4i\sqrt{2}$  & $0$
    \end{tabular}\right),
\end{align}
\vspace{-0.3cm}
\begin{align}
    &f^{abc}\overline{\lambda}_1^a \overline{\lambda}_2^b \lambda_4^c = f^{abc}\overline{\lambda}_2^a \lambda_3^b \lambda_4^c =  \left(
    \begin{tabular}{cc}
       $0$  & $4i\sqrt{2}$ \\
       $-4i\sqrt{2}$  & $0$
    \end{tabular}\right), 
\end{align}
\vspace{-0.3cm}
\begin{align}
    &
    d^{abc}\overline{\lambda}_1^a \overline{\lambda}_2^b \lambda_3^c = d^{abc}\overline{\lambda}_1^a \overline{\lambda}_2^b \lambda_4^c = \frac{1}{9}\left(
    \begin{tabular}{cc}
       $-40$  & $0$ \\
       $0$  & $20$
    \end{tabular}\right), 
\end{align}
\vspace{-0.3cm}
\begin{align}
&d^{abc}\overline{\lambda}_1^a \lambda_3^b \lambda_4^c =  d^{abc}\overline{\lambda}_2^a \lambda_3^b \lambda_4^c = \frac{1}{9}\left(
    \begin{tabular}{cc}
       $40$  & $0$ \\
       $0$  & $-20$
    \end{tabular}\right).
\end{align}
For $|\mathbf{1}_{13}\mathbf{1}_{24}\rangle,\;|\mathbf{8}_{13}\mathbf{8}_{24}\rangle$ color basis
\begin{align}
    &\bar\lambda_1^c\bar\lambda_2^c=\lambda_3^c\lambda_4^c= \begin{pmatrix}
       0 & 4\sqrt{2}/3 \\ 4\sqrt{2}/3 & -4/3
    \end{pmatrix},
\end{align}
\vspace{-0.3cm}
\begin{align}    
    & \bar\lambda_1^c\lambda_3^c=\bar\lambda_2^c\lambda_4^c= \begin{pmatrix}
        -16/3 & 0 \\0 & 2/3
    \end{pmatrix},
\end{align}
\vspace{-0.3cm}
\begin{align}
    & \bar\lambda_1^c\lambda_4^c=\bar\lambda_2^c\lambda_3^c= \begin{pmatrix}
        0 & -4\sqrt{2}/3 \\ -4\sqrt2/3 &-14/3
    \end{pmatrix},
\end{align}
\vspace{-0.3cm}
\begin{align}
    &f^{abc}\overline{\lambda}_1^a \overline{\lambda}_2^b \lambda_3^c = f^{abc}\overline{\lambda}_1^a \lambda_3^b \lambda_4^c = \left(
    \begin{tabular}{cc}
       $0$  & $-4i\sqrt{2}$ \\
       $4i\sqrt{2}$  & $0$
    \end{tabular}\right),
\end{align}
\vspace{-0.3cm}
\begin{align}
    &f^{abc}\overline{\lambda}_1^a \overline{\lambda}_2^b \lambda_4^c = f^{abc}\overline{\lambda}_2^a \lambda_3^b \lambda_4^c = \left(
    \begin{tabular}{cc}
       $0$  & $4i\sqrt{2}$ \\
       $-4i\sqrt{2}$  & $0$
    \end{tabular}\right),
\end{align}
\vspace{-0.3cm}
\begin{align}
    &d^{abc}\overline{\lambda}_1^a \overline{\lambda}_2^b \lambda_3^c =  d^{abc}\overline{\lambda}_1^a \overline{\lambda}_2^b \lambda_4^c = \frac{1}{9} \left(
    \begin{tabular}{cc}
       $0$  & $20\sqrt{2}$ \\
       $20\sqrt{2}$  & $-20$
    \end{tabular}\right),
\end{align}
\vspace{-0.3cm}
\begin{align}
    &d^{abc}\overline{\lambda}_1^a \lambda_3^b \lambda_4^c = d^{abc}\overline{\lambda}_2^a \lambda_3^b \lambda_4^c = \frac{1}{9}\left(
    \begin{tabular}{cc}
       $0$  & $-20\sqrt{2}$ \\
       $-20\sqrt{2}$  & $20$
    \end{tabular}\right).
\end{align}
Other cases are obtained by index symmetries.

% The former Spin matrices appendix has been removed.

\section{Matrix elements and transition vertices} 
\label{app:primitive_matrix_elements}

This appendix summarizes the matrix elements from which the bare compact Hamiltonian \(H_{PP}\) and the compact--continuum transition piece \(H_{PQ}\) and \(H_{QP}\) are constructed.  For a fixed isospin sector, the flavor-isospin factor of the bare compact basis is suppressed in
the notation
\begin{equation}
    \ket{B_A^P}
    =
    \ket{\varphi_A^P}
    \otimes
    \ket{\chi_A^{CS}},
\end{equation}
where \(A\) collectively labels the Gaussian widths, Jacobi rearrangement, orbital structure, and color-spin component.  When \(\ket{B_A^P}\) is a Pauli-projected linear combination, such as a \(b\pm c\) combination, all matrix elements below are evaluated after expanding the linear combination, including the corresponding cross terms.  Each individual term of the microscopic quark Hamiltonian is written schematically as
\begin{equation}
    H_{4q}^{\rm QM}
    =
    \sum_t
    \widehat{\Omega}^{\,\mathrm{int}}_t\,
    \widehat h^{\,\mathrm{sp}}_t .
    \label{eq:H4q_term_decomposition}
\end{equation}
Here \(t\) includes the rest-mass and kinetic terms, each two-body pair \((ij)\) in \(V_{ij}^{C}\), \(V_{ij}^{CS}\), and \(V_{\mathrm{III},ij}\), and each three-body triplet \((ijk)\) in \(V_{\mathrm{III},ijk}^{(3)}\) or \(V_{\rm TGE}^{(3)}\).  The operator \(\widehat{\Omega}^{\,\mathrm{int}}_t\) acts on the color-spin-flavor degrees of freedom, while \(\widehat h^{\,\mathrm{sp}}_t\) acts on the spatial coordinates.  A sum of several factorized terms is understood when a given interaction contains more than one color-spin structure.

\subsection{Bare compact matrix elements}

The bare compact space overlap and Hamiltonian matrices are
\begin{align}
    \mathcal O_{AB}^{PP}
    &\equiv
    \braket{B_A^P|B_B^P}, \qquad H_{AB}^{PP}
    \equiv
    \bra{B_A^P}
    H_{4q}^{\rm QM}
    \ket{B_B^P}.
    \label{eq:HPP_primitive_definition}
\end{align}
For an individual Hamiltonian term \(t\), the matrix element is $H_{AB}^{PP,(t)} = C_{AB}^{(t)}\, I_{AB}^{(t)}$, where
\begin{align}
    C_{AB}^{(t)}
    &=
    \bra{I\otimes\chi_A^{CS}}
    \widehat{\Omega}^{\,\mathrm{int}}_t
    \ket{I\otimes\chi_B^{CS}},
    \\
    I_{AB}^{(t)}
    &=
    \int d^9X_{\mathcal C}\,
    \varphi_A^{P\,*}(\mathbf X_{\mathcal C})\,
    \widehat h^{\,\mathrm{sp}}_t\,
    \varphi_B^P(\mathbf X_{\mathcal C}),
    \label{eq:HPP_spatial_integral}
\end{align}
and $\mathbf X_{\mathcal C} =(\mathbf x_{\mathcal C},  \mathbf y_{\mathcal C},  \mathbf z_{\mathcal C})$.
For example, a two-body central interaction contributes
\begin{align}
    &H_{AB}^{PP,(ij,C)}
    =
    \bra{I\otimes\chi_A^{CS}}
    \left(-\frac{3}{4}F_i^cF_j^c\right)
    \ket{I\otimes\chi_B^{CS}}
    \nonumber\\
    &\quad\times
    \int d^9X_{\mathcal C}\,
    \varphi_A^{P\,*}(\mathbf X_{\mathcal C})
    \left(
        -\frac{\kappa}{r_{ij}}
        +\sigma r_{ij}
        -D
    \right)
    \varphi_B^P(\mathbf X_{\mathcal C}).
    \label{eq:HPP_pair_example}
\end{align}
Likewise, a three-body term contributes
\begin{align}
    &H_{AB}^{PP,(ijk)}
    =
    \bra{I\otimes\chi_A^{CS}}
    \widehat{\Omega}^{\,\mathrm{int}}_{ijk}
    \ket{I\otimes\chi_B^{CS}}
    \nonumber\\
    &\quad\times
    \int d^9X_{\mathcal C}\,
    \varphi_A^{P\,*}(\mathbf X_{\mathcal C})\,
    h_{ijk}^{\mathrm{sp}}
    (\mathbf r_{ij},\mathbf r_{jk},\mathbf r_{ki})\,
    \varphi_B^P(\mathbf X_{\mathcal C}).
    \label{eq:HPP_threebody_example}
\end{align}
If the bra and ket are defined in different Jacobi rearrangements, all pair coordinates are first expressed in one common Jacobi set using the linear transformations \(U_{\mathcal C'\mathcal C}\).  The transformations used here have unit Jacobian.  The total matrix is assembled as
\begin{equation}
    H_{AB}^{PP}
    =
    \sum_t H_{AB}^{PP,(t)},
\end{equation}
and the bare compact states are obtained from
\begin{equation}
    \sum_B H_{AB}^{PP}c_B^{(n)}
    =
    M_n^{(0)}
    \sum_B \mathcal O_{AB}^{PP}c_B^{(n)}.
    \label{eq:compact_gevp_appendix}
\end{equation}
After normalization,
\begin{equation}
    c^{(m)\dagger}\mathcal O^{PP}c^{(n)}
    =
    \delta_{mn},
\end{equation}
the bare compact seed basis satisfies
\begin{align}
    (H_{PP})_{mn}
    &=
    c^{(m)\dagger}H^{PP}c^{(n)}
    =
    M_n^{(0)}\delta_{mn},
    \\
    (\mathcal O_{PP})_{mn}
    &=
    c^{(m)\dagger}\mathcal O^{PP}c^{(n)}
    =
    \delta_{mn}.
\end{align}

\subsection{Compact--continuum vertex}

Let \(\rho\) label a meson-meson rearrangement in channel \(\alpha\).
The isospin-projected two-meson continuum state may be written as
\begin{equation}
    \ket{\Phi_{\alpha,p}^{Q,I}}
    =
    \sum_{\rho}
    s_\rho^I
    \ket{\varphi_{\alpha,p}^{Q,\rho}}
    \otimes
    \ket{\chi_{\alpha,\rho}^{CS}}
    \otimes
    \ket{F_{\alpha,\rho}^{I}},
    \label{eq:Q_state_rearrangement_expansion}
\end{equation}
where \(s_\rho^I\) contains the isospin projection coefficient.  Its spatial part is
\begin{equation}
    \varphi_{\alpha,p}^{Q,\rho}
    (\mathbf X_{\mathcal C})
    =
    \phi_{M_1}^{\rho}
    \phi_{M_2}^{\rho}
    j_0\!\left(
        \frac{pR_\rho}{\hbar c}
    \right),
    \label{eq:Q_spatial_primitive}
\end{equation}
with the internal meson coordinates and \(R_\rho\) expressed in the common Jacobi set \(\mathcal C\).  The Hamiltonian and overlap transition vertex elements are
\begin{align}
    K_{\alpha A}^{QP}(p)
    &\equiv
    \bra{\Phi_{\alpha,p}^{Q,I}}
    H_{4q}^{\rm QM}
    \ket{B_A^P},\\
    \mathcal O_{\alpha A}^{QP}(p)
    &\equiv
    \braket{\Phi_{\alpha,p}^{Q,I}|B_A^P}.
    \label{eq:PQ_primitive_kernels}
\end{align}
For an individual Hamiltonian term \(t\),
\begin{equation}
    K_{\alpha A}^{QP,(t)}(p)
    =
    \sum_\rho
    s_\rho^I\,
    C_{\alpha A,\rho}^{(t)}\,
    I_{\alpha A,\rho}^{(t)}(p),
    \label{eq:PQ_factorized_term}
\end{equation}
where
\begin{align}
    C_{\alpha A,\rho}^{(t)}
    &=
    \bra{
        \chi_{\alpha,\rho}^{CS}
        \otimes F_{\alpha,\rho}^{I}
    }
    \widehat{\Omega}^{\,\mathrm{int}}_t
    \ket{
        \chi_A^{CS}
        \otimes I
    },\\
    I_{\alpha A,\rho}^{(t)}(p)
    &=
    \int d^9X_{\mathcal C}\,
    \varphi_{\alpha,p}^{Q,\rho\,*}
    (\mathbf X_{\mathcal C})\,
    \widehat h^{\,\mathrm{sp}}_t\,
    \varphi_A^P(\mathbf X_{\mathcal C}).
    \label{eq:PQ_spatial_integral}
\end{align}
Thus the smallest explicitly evaluated Hamiltonian contribution has the form
\begin{align}
    \bra{
        \phi_{M_1}^{\rho}
        \phi_{M_2}^{\rho}
        j_0(pR_\rho/\hbar c)
        \otimes
        \chi_{\alpha,\rho}^{CS}
        \otimes
        F_{\alpha,\rho}^{I}
    }\nonumber\\
    \widehat{\Omega}^{\,\mathrm{int}}_t
    \widehat h^{\,\mathrm{sp}}_t
    \ket{
        \varphi_A^P
        \otimes
        \chi_A^{CS}
        \otimes
        I
    } .
    \label{eq:minimal_PQ_matrix_element}
\end{align}
The corresponding overlap is
\begin{align}
    \mathcal O_{\alpha A}^{QP}(p)
    &=
    \sum_\rho
    s_\rho^I\,
    C_{\alpha A,\rho}^{(0)}\,
    I_{\alpha A,\rho}^{(0)}(p),\\
    C_{\alpha A,\rho}^{(0)}
    &=
    \braket{
        \chi_{\alpha,\rho}^{CS}
        \otimes F_{\alpha,\rho}^{I}
        |
        \chi_A^{CS}
        \otimes I
    },\\
    I_{\alpha A,\rho}^{(0)}(p)
    &=
    \int d^9X_{\mathcal C}\,
    \varphi_{\alpha,p}^{Q,\rho\,*}
    (\mathbf X_{\mathcal C})\,
    \varphi_A^P(\mathbf X_{\mathcal C}).
    \label{eq:PQ_overlap_primitive}
\end{align}
The reverse vertices are defined analogously,
\begin{align*}
    K_{A\alpha}^{PQ}(p)
    &=
    \bra{B_A^P}
    H_{4q}^{\rm QM}
    \ket{\Phi_{\alpha,p}^{Q,I}},\\
    \mathcal O_{A\alpha}^{PQ}(p)
    &=
    \braket{B_A^P|\Phi_{\alpha,p}^{Q,I}}.
\end{align*}
The elements are contracted with the bare compact seed coefficients:
\begin{align}
    K_{\alpha n}^{QP}(p)
    &=
    \sum_A
    c_A^{(n)}
    K_{\alpha A}^{QP}(p), \\
    \mathcal O_{\alpha n}^{QP}(p)
    &=
    \sum_A
    c_A^{(n)}
    \mathcal O_{\alpha A}^{QP}(p),
    \\
    K_{m\alpha}^{PQ}(p)
    &=
    \sum_A
    c_A^{(m)*}
    K_{A\alpha}^{PQ}(p),
    \\
    \mathcal O_{m\alpha}^{PQ}(p)
    &=
    \sum_A
    c_A^{(m)*}
    \mathcal O_{A\alpha}^{PQ}(p).
    \label{eq:PQ_seed_contraction}
\end{align}
The generalized transition vertices entering the pole equation are
therefore
\begin{align}
    \mathcal W_{\alpha n}^{QP}(E;p)
    &=
    K_{\alpha n}^{QP}(p)
    -
    E\,\mathcal O_{\alpha n}^{QP}(p),\\ 
    \mathcal W_{m\alpha}^{PQ}(E;p)
    &=
    K_{m\alpha}^{PQ}(p)
    -
    E\,\mathcal O_{m\alpha}^{PQ}(p).
    \label{eq:W_seed_appendix}
\end{align}
Equation~\eqref{eq:compact_gevp_appendix} implies
\begin{equation}
    \bra{B_A^P}
    H_{4q}^{\rm QM}
    \ket{\Psi_n^P}
    =
    M_n^{(0)}
    \braket{B_A^P|\Psi_n^P}
\end{equation}
for every bare compact test basis state \(\bra{B_A^P}\).  It does not imply
\begin{equation}
    \bra{\Phi_{\alpha,p}^{Q,I}}
    H_{4q}^{\rm QM}
    \ket{\Psi_n^P}
    =
    M_n^{(0)}
    \braket{\Phi_{\alpha,p}^{Q,I}|\Psi_n^P}.
\end{equation}
The difference between these two quantities is precisely what allows a nonvanishing compact--continuum transition vertex.

% REVISION-BEGIN: merged and condensed additional-solution discussion
\section{Additional solutions and Jacobi-generated partial waves}
\label{app:hidden_partial_waves}

\begin{figure}[!htbp]
\centering
\includegraphics[width=0.92\columnwidth]{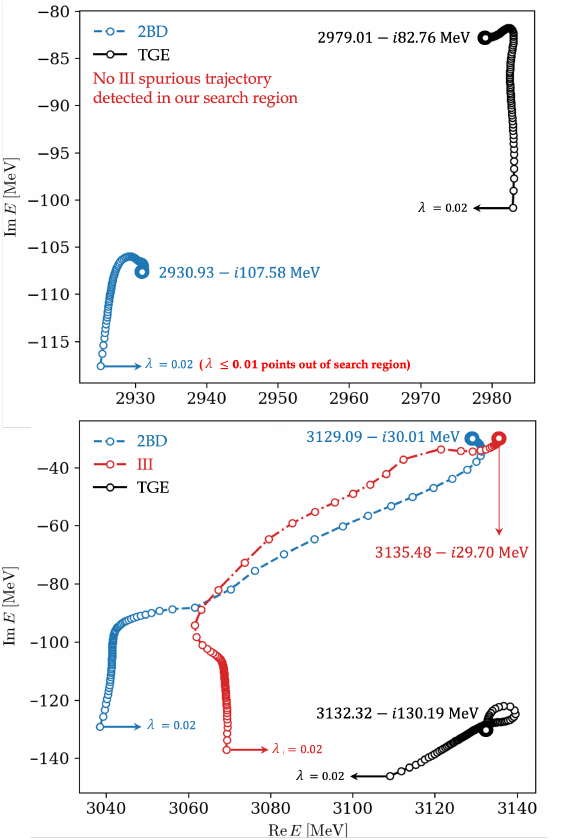}
\caption{
Additional finite-coupling solutions near the seed~$2$ (upper) and seed~$3$ (lower) regions with $\Gamma_{K^*}=47.3~\mathrm{MeV}$.
The auxiliary parameter $\lambda$ increases along the trajectories, with the smallest displayed value $\lambda=0.02$.
The colors identify 2BD (blue), III (red), and TGE (black).
No III trajectory is found in the searched seed~$2$ region.
These additional roots are reported separately from the $P$ branches connected to bare compact seeds.
}
\label{fig:spurious}
\end{figure}

Figure~\ref{fig:spurious} shows additional roots that enter the displayed energy window at nonzero auxiliary parameter $\lambda$.
The displayed trajectories do not establish a connection to a bare compact seed as $\lambda\to0$.
These roots are kept separate from the $P$-branch spectrum in Table~\ref{tab:pole_summary_all_seeds}.

\subsection{Partial waves generated by the Gaussian basis}

The additional trajectories are found with the full multi-Jacobi basis, whereas analogous trajectories are absent when the bare compact basis is restricted to the $a$ set.
This dependence motivates examining the angular content generated by Jacobi rearrangements.
An $SSS$ Gaussian in one rearrangement contains higher partial waves in another, according to the standard coupling of orbital tensors \cite{Stancu1996,Hiyama:2003cu}.

Let $\mathbf X_a=(\mathbf x_a,\mathbf y_a,\mathbf z_a)^T$ and $\mathbf X_b=(\mathbf x_b,\mathbf y_b,\mathbf z_b)^T$.
The mass-dependent coordinate transformation and the corresponding Gaussian are
\begin{align}
\mathbf X_a&=U_{ab}\mathbf X_b,
\label{eq:appendix_Jacobi_transformation}\\
\Phi_a^{SSS}&=\exp(-\mathbf X_a^T\mathcal V_a\mathbf X_a),
\quad \mathcal V_a=\operatorname{diag}(\nu_x,\nu_y,\nu_z),
\label{eq:appendix_a_SSS_Gaussian}\\
\Phi_a^{SSS}&=\exp(-\mathbf X_b^T\mathcal A_b\mathbf X_b),
\quad \mathcal A_b=U_{ab}^T\mathcal V_aU_{ab}.
\label{eq:appendix_transformed_Gaussian}
\end{align}
The off-diagonal elements of $\mathcal A_b$ give
\begin{align}
\Phi_a^{SSS}
&=\Phi_b^{\rm diag}\exp\big[-2A_{xy}\mathbf x_b\cdot\mathbf y_b
\nonumber\\
&\qquad-2A_{xz}\mathbf x_b\cdot\mathbf z_b
-2A_{yz}\mathbf y_b\cdot\mathbf z_b\big],
\label{eq:appendix_Gaussian_factorization}
\end{align}
where $\Phi_b^{\rm diag}=\exp[-A_{xx}x_b^2-A_{yy}y_b^2-A_{zz}z_b^2]$.
Expanding the cross terms generates $PPS$, $PSP$, and $SPP$ components, respectively, with total orbital angular momentum $L=0$.
For example, using $\mathcal Y_{\ell m}(\mathbf r)=r^\ell Y_{\ell m}(\hat{\mathbf r})$, the term linear in $A_{xz}$ is
\begin{equation}
\Phi_a^{SSS}\supset
\frac{8\pi A_{xz}}{\sqrt{3}}\Phi_b^{\rm diag}
\left[\mathcal Y_1(\mathbf x_b)\otimes\mathcal Y_1(\mathbf z_b)\right]_{00}.
\label{eq:hidden_PSP_component}
\end{equation}
Higher powers generate further partial waves.
The same expansion also applies to an $a$-set Gaussian, so the restricted-basis test probes the full rearrangement structure rather than an isolated $P$-wave component.

In the $b=(13)(24)$ coordinates, the $PSP$ term has the angular structure of a $D_1({}^1P_1)K({}^1S_0)$ component with relative orbital momentum $L_{\rm rel}=1$ and total $J^P=0^+$.
The $SPP$ term similarly has a $D({}^1S_0)K_1({}^1P_1)$ component.
The retained color-spin space permits these projections.
With $\mathcal P_{14}=|\mathrm{CSI}_1\rangle\langle\mathrm{CSI}_1|+|\mathrm{CSI}_4\rangle\langle\mathrm{CSI}_4|$ and the common isospin factor suppressed, the color-singlet meson-pair state with both constituent-pair spins zero obeys
\begin{equation}
\mathcal P_{14}|\chi_{00}^{(b)}\rangle
=\frac{1}{2\sqrt{3}}|\mathrm{CSI}_1\rangle
+\frac{1}{\sqrt{2}}|\mathrm{CSI}_4\rangle\ne0.
\label{eq:retained_CSI_projection}
\end{equation}
Its squared norm is $7/12$.
These are internal partial-wave projections of the bare compact states.
Independent $D_1K$ and $DK_1$ scattering channels would additionally require their continuum propagators, thresholds, and boundary conditions; the present two-meson continuum space contains only $DK$ and $D^*K^*$.

\subsection{Interpretation of the additional roots}

The additional roots can be examined using the uncoupled limit of the pole equation.
For a finite limit $E_{\rm add}(\lambda)\to E_0$ away from singularities of the explicit continuum resolvent,
\begin{align}
0&=\lim_{\lambda\to0}\det D(E_{\rm add}(\lambda),\lambda)
\nonumber\\
&=\det[E_0\mathbf 1_P-M^{(0)}].
\label{eq:additional_root_limit_proof}
\end{align}
A regular finite limit therefore coincides with a bare compact mass.
A root may instead approach a singularity of the explicit two-meson continuum resolvent or leave the finite-energy region.

A schematic large-$|E|$ estimate illustrates the latter possibility.
Taking $\mathcal W\sim-E\mathcal O$, $G_Q\sim E^{-1}$, and $k\sim E^{1/2}$, and suppressing additional energy dependence from the continued form factors, gives
\begin{equation}
\Sigma^{\rm ref}(E)\sim E,
\qquad J^\alpha(E)\sim E^{5/2}.
\label{eq:reference_jump_asymptotic_comparison}
\end{equation}
Balancing $E-M^{(0)}-\lambda^2J(E)\simeq0$ then gives
\begin{equation}
|E_{\rm add}(\lambda)|\propto\lambda^{-4/3}.
\label{eq:additional_root_scaling}
\end{equation}
This is conditional power counting, rather than a numerically established asymptotic law for the Gaussian vertices.
The sheet-continuation terms also dominate the reported residue decomposition of the additional roots.

The nominal $D_1(2420)K$ and $DK_1(1270)$ thresholds, near $2.92$ and $3.12~\mathrm{GeV}$, overlap the two displayed energy regions \cite{ParticleDataGroup2024}.
Together with the rearrangement dependence, this correspondence suggests a possible role for the internal $P$-wave components in the continued transition vertices.
The $D_1K$ and $DK_1$ channels and the partial-wave-resolved vertices have not been calculated explicitly here.
Resolving the $PSP$ and $SPP$ vertex contributions or adding these channels to $Q$ would provide a direct test of this interpretation.
% REVISION-END

\bibliography{PRD_style_refs}% Produces the bibliography via BibTeX.

\end{document}